%% file: main.tex
\documentclass[acmsmall,nonacm]{acmart}
\usepackage{booktabs}
\usepackage{tikz}
\usetikzlibrary{positioning,arrows.meta}
\input{uretilen/macros}

\setcopyright{none}
\newcommand{\RN}{\mathrm{RN}}
\newcommand{\code}[1]{\texttt{#1}}
\newtheorem{prop}{Proposition}


\hypersetup{pdfauthor={Oguz Ergin},pdfcreator={},pdfproducer={}}
\begin{document}

\title[Choosing Shortest Decimals in Vector Lanes]{Choosing Shortest Decimals in Vector Lanes: Fast Conversion of Floating-Point Arrays to Text}

\author{O\u{g}uz Ergin}
\orcid{0000-0003-2701-3787}
\email{oergin@etu.edu.tr}
\affiliation{%
  \institution{TOBB University of Economics and Technology}
  \city{Ankara}
  \country{T\"{u}rkiye}}
\affiliation{%
  \institution{University of Sharjah}
  \city{Sharjah}
  \country{United Arab Emirates}}

\begin{abstract}
Writing numerical arrays as text often requires, for every number, the shortest decimal string that reads back to the same value. Current libraries find it for one number at a time and use vector instructions only within it. The algorithm presented here keeps a different number in each vector lane, from the choice of the shortest decimal to the layout of characters. Where scalar programs make this choice with a wide integer product, it uses fused multiply-add operations on pairs of doubles and a proven error bound. Numbers too close to call are decided again with three doubles, whose error is proven to be far below the smallest nonzero distance to a decision boundary. In all tests, the output equalled that of \code{std::to\_chars}. For arrays of 4096 doubles, averaged over nine data sets, the new program is \nSixLo{} to \nSixHi{} times as fast as the fastest of three recent libraries, depending on the processor core (six types from Intel and AMD). If every call converts new data, the factors are \nSixStrLo{} to \nSixStrHi. With additional tuned programs in the comparison, the average gain is still at least a factor of \nSixAllLo. Arrays need about two dozen numbers before the method pays off.
\end{abstract}


\maketitle
\hypersetup{pdfauthor={Oguz Ergin},pdfcreator={},pdfproducer={}}

\section{Introduction}
Much numerical data leaves programs as text. Comma-separated files, JSON documents, logs and database result sets all store floating-point numbers as decimal strings. The cost of this conversion shows, for example, in database protocols that send results as text~\cite{raasveldt2017hostage}. The reverse direction, reading text, has already gained much from vector instructions~\cite{langdale2019simdjson,lemire2021parsing}.

A good writer does not print a fixed number of digits. It prints the \emph{shortest} decimal string that reads back to exactly the same floating-point number, and among strings of that length it prints the one closest to the original value. Python, JavaScript engines and \code{std::to\_chars} in C++ all choose the digits of their default output in this way, with small differences in the format. Finding the shortest string is the costly part. The exact value of a 64-bit number can have hundreds of decimal digits, and the algorithm has to decide after which digit it can stop.

More than three decades of work have made this decision cheap for a single number. The first exact algorithms used integers of arbitrary length~\cite{steele1990dragon,burger1996free}. Later ones replaced them with a few multiplications of the significand by a tabulated power of ten~\cite{loitsch2010grisu,adams2018ryu,giulietti2020schubfach,jeon2022dragonbox}. The fastest libraries we know of are \.Zmij~\cite{zverovich2026zmij}, xjb~\cite{xiang2026xjb} and fff~\cite{gen7402026}. On the faster cores of the desktop processor used in this paper, \.Zmij and xjb need 7.4 to 7.5\,ns per number on average, and fff needs between 4.6 and 9.8\,ns on the nine data sets of Table~\ref{tab:double}. All three already use vector instructions, but they use them inside one number, to split its significand into digits or to insert the decimal point.

\begin{figure}[t]
\centering
\begin{tikzpicture}[font=\footnotesize,c/.style={draw=black!55,minimum height=6mm,minimum width=14.5mm,inner sep=0pt},n/.style={font=\scriptsize,text=black!70,align=center}]
\foreach \x/\s in {0/3141,1/5926,2/5358,3/9793} \node[c,fill=blue!7] at (\x*1.45,0) {\s};
\foreach \x/\s in {0/0.3,1/21.7,2/36.6,3/1453} \node[c,fill=orange!15] at (7.1+\x*1.45,0) {\s};
\node at (2.175,0.62) {\textbf{Within a number}};
\node at (9.275,0.62) {\textbf{Across numbers}};
\node[n] at (2.175,-0.62) {four parts of the digits of one number};
\node[n] at (9.275,-0.62) {four numbers, one in each lane};
\end{tikzpicture}
\caption{Two ways to use the lanes of a vector register. Current libraries keep the digits of a single number in the register, shown here for the significand 3141592653589793. B\"uke keeps a different number in each lane.}
\label{fig:lanes}
\Description{Two registers of four lanes. The left one holds the sixteen digits of one number in groups of four. The right one holds the four numbers 0.3, 21.7, 36.6 and 1453.}
\end{figure}
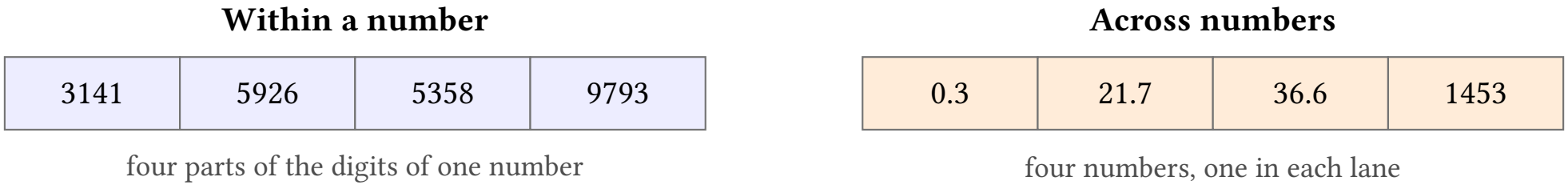

Arrays offer another kind of parallelism. If an array holds thousands of numbers, one vector register can hold four of them, and one instruction can advance all four (Figure~\ref{fig:lanes}). A recent experimental review observes that current algorithms make little use of fused multiply-add (FMA) and vector instructions, and suggests converting several numbers in parallel as future work~\cite{champagne2026review}. It leaves open how the shortest decimal can be chosen in vector lanes, and this decision is the difficult step. The libraries compute the product of a 64-bit integer and another of 128 bits, or in fff often 64 bits, and look at the bits in the middle of the result. On x86-64 processors no vector instruction returns the upper half of a 64-bit product. A vector program has to build the product from pieces of 32 bits, or of 52 bits on processors with the IFMA extensions~\cite{intelsdm}. With 32-bit pieces and a factor of 128 bits this takes six to eight multiplications, depending on how many bits of the product are kept, and the additions that carry between them.

This paper answers the open question with B\"uke,\footnote{\emph{B\"uke} is an Old Turkic word for a dragon or a large serpent. It appears in the eleventh-century dictionary of Mahmud al-Kashgari~\cite[vol.~III, p.~227]{atalay1992}, see also~\cite{gul2015}. The name continues a line of dragon names for algorithms of this kind, among them Dragon4, Dragonbox and \.Zmij.} an algorithm that makes the decision in floating-point arithmetic instead. Each number is first scaled by a power of ten that brings 15 or 16 digits of a normal number in front of the decimal point. After scaling, the values that read back to the same number form an interval shorter than one. If it contains an integer, the digits of this integer are the shortest output. If not, one more digit is needed. The scaled number is computed as a sum of two doubles with FMA operations, and the result of the test is used only when the number is farther from the boundary than the error of the computation. This settles most numbers of most arrays. A number that is too close to a boundary goes, together with its neighbours in the vector, to a second level, the \emph{exact level}, which carries three doubles instead of two. Its arithmetic is still rounded, but its decisions are exact. We show by exact arithmetic over all exponents that it can always tell a value on the boundary from a value near it. Apart from some powers of two, whose rounding intervals have a different shape, the vector code therefore never has to call a slower algorithm to make this decision. The floating-point form has two benefits. The decision needs no instructions beyond AVX2 and FMA, and it is faster. The same program with a decision built from vector integer products is slower. The loss is \nAblIfmaMin\% to \nAblIntMax\% on average over four data sets with long numbers and \nAblShortMin\% to \nAblShortMax\% for each of three sets with short ones, depending on the processor and on the width of the products. If the decision leaves the vector lanes and uses a scalar integer product, the loss is larger. For long numbers the time then grows by factors of \nAblScalarP{} and \nAblScalarE{} on the two core types of the desktop processor (Section~\ref{sec:stages}).

The paper makes the following contributions.
\begin{itemize}
\item B\"uke, an algorithm that produces the shortest decimal strings of an array with one number per vector lane from the choice of the shortest decimal to the layout of the characters (Section~\ref{sec:algorithm}).
\item The smallest nonzero distances between a scaled double and its two decision boundaries, and a matching error bound for each arithmetic step. Together they prove that the two decisions are right for every double. The digits, the layout and the single-precision version are covered by tests, for single precision over all numbers (Section~\ref{sec:correctness}).
\item A mode for arrays that contain many zeros. Zeros are the one common value that existing libraries print almost for free, and this mode keeps the vector code ahead of them at every fraction of zeros we measured (Section~\ref{sec:zeros}).
\item A software package with a vector version for processors with AVX2 and FMA, a portable version in standard C++, tests, and the programs that evaluate the proof (Section~\ref{sec:software}).
\item An evaluation against 27 builds of three recent libraries, on six core types of two manufacturers, for synthetic and real data and for array lengths from 4 to 65536 (Section~\ref{sec:evaluation}).
\end{itemize}

\section{Background}
\label{sec:background}
\subsection{Rounding interval}
A positive finite double has the form $v=c\cdot 2^{e}$, where $c$ is an integer below $2^{53}$ and $e\ge -1074$. If $v$ is normal, then $c\ge 2^{52}$. A reader that rounds to nearest maps every real number between the midpoints to the two neighbours of $v$ back to $v$. This set is the \emph{rounding interval} of $v$. Its half-width is $2^{e-1}$ on both sides, and its end points belong to it exactly when $c$ is even. When $c=2^{52}$ the neighbour below is closer, so the lower half-width is $2^{e-2}$. The smallest normal number is the only exception, because the spacing does not change there. We call the numbers with the shorter lower half \emph{powers of two} and all others \emph{regular}.

The shortest output of $v$ is the decimal number in the rounding interval that has the fewest significant digits. If several have this length, the one closest to $v$ is taken.

\subsection{The decision in scaled form}
Following Schubfach~\cite{giulietti2020schubfach} and the libraries derived from it, we divide everything by a power of ten chosen from the exponent alone. Let
\begin{equation}
k=\lfloor e\log_{10}2\rfloor,\qquad S=2^{e}\cdot 10^{-(k+1)},\qquad y=c\,S .
\end{equation}
Then $v=y\cdot 10^{k+1}$ and $\tfrac1{10}\le S<1$. In these units the rounding interval of a regular number is centred at $y$ and has the total width $S$. The interval is shorter than one, so it contains at most one integer. It is at least one tenth long, so it always contains a multiple of one tenth. This gives a rule with two steps.

\begin{prop}
\label{prop:rule}
Let $v$ be regular, let $N$ be the integer nearest to $y$ and let $d=y-N$.
\begin{enumerate}
\item If $|d|<S/2$, or if $|d|=S/2$ and $c$ is even, the shortest output of $v$ is $N\cdot 10^{k+1}$ with trailing zeros removed.
\item Otherwise let $t$ be the integer nearest to $10d$. The shortest output of $v$ is $(10N+t)\cdot 10^{k}$.
\end{enumerate}
\end{prop}
\begin{proof}
A decimal with fewer digits lies on a coarser grid of powers of ten. In the first case $N$ is the only integer in the interval. Every coarser grid is a subset of the integers, so the shortest decimal can only be $N$. A decimal on a finer grid can have as few digits as $N$ only if $N=1$, which occurs only for the subnormal number with $c=2$. There $y\approx0.99$, and 1 is closer to it than 0.9. In the second case the interval contains no integer. The next grid is the multiples of one tenth. If several of them lie in the interval, they have the same number of digits, because no integer separates them, and the rule asks for the closest one. The multiple closest to $y$ is at most $\tfrac1{20}\le S/2$ away, so it is in the interval. If this distance equals $S/2$, then $S=\tfrac1{10}$, which occurs only for $e=0$. In that case $y=c/10$ is itself a multiple of one tenth.
\end{proof}

\begin{figure}[t]
\centering
\begin{tikzpicture}[x=9.6cm,font=\footnotesize,n/.style={font=\scriptsize,align=center}]
\fill[blue!12] (-0.3886,-0.24) rectangle (0.1665,0.24);
\fill[orange!22] (0.1665,-0.24) rectangle (0.7216,0.24);
\draw[black!55] (-0.3886,-0.24) -- (-0.3886,0.24) (0.1665,-0.24) -- (0.1665,0.24) (0.7216,-0.24) -- (0.7216,0.24);
\draw[black!70] (-0.47,0) -- (0.80,0);
\foreach \i in {-4,...,7} \draw[black!70] (\i*0.1,-0.07) -- (\i*0.1,0.07);
\draw[line width=0.9pt] (0,-0.24) -- (0,0.42);
\draw[line width=0.9pt] (0.4,-0.16) -- (0.4,0.42);
\node[above] at (0,0.40) {$N$};
\node[above] at (0.4,0.40) {$N+\frac{4}{10}$};
\fill[blue!65!black] (-0.1110,0) circle[radius=1.9pt];
\fill[orange!75!black] (0.4441,0) circle[radius=1.9pt];
\node[n,below] at (-0.1110,-0.27) {$y\approx N-0.111$\\ output \code{0.3}};
\node[n,below] at (0.4441,-0.27) {$y\approx N+0.444$\\ output \code{0.30000000000000004}};
\end{tikzpicture}
\caption{The two cases of Proposition~\ref{prop:rule} for the double closest to 0.3 and the next larger double, which is the result of $0.1+0.2$. Both have $k=-17$, $S\approx0.555$ and $N=3\cdot10^{15}$. The dots are the scaled values, the shaded areas their rounding intervals, and the ticks the multiples of one tenth. $N$ lies in the left interval but not in the right one, whose number needs the extra digit 4.}
\label{fig:rule}
\Description{A number line with two adjacent intervals. The integer N lies inside the left interval. The right interval contains no integer, and the multiple of one tenth closest to its centre is N plus four tenths.}
\end{figure}
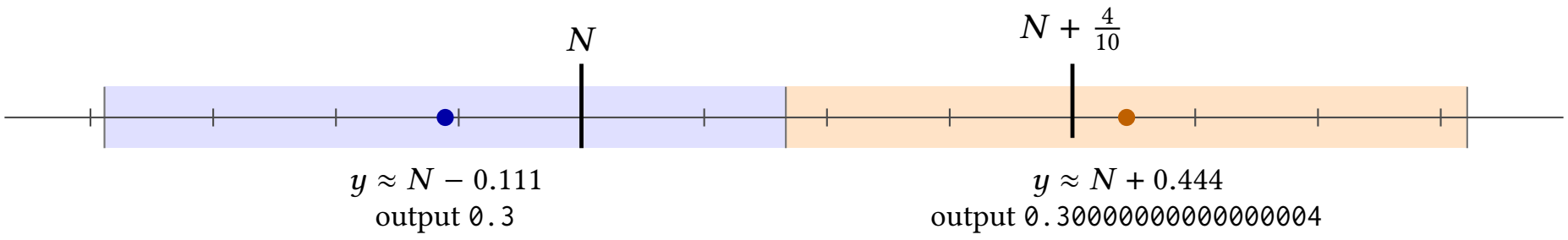

Figure~\ref{fig:rule} shows both cases for two neighbouring doubles. When $10d$ lies exactly between two integers, we take the even one, as the C++ library does. For a power of two the lower half of the interval is only $S/4$ long, and the multiple of one tenth closest to $y$ may fall outside it. We return to this case in Section~\ref{sec:exact}. The first case of the rule remains valid. The interval of a power of two has the width $\tfrac34S<1$, so it still contains at most one integer. If $N$ lies in it, then $N$ is the shortest output, because $c$ is even and both end points belong to the interval.

The integer $N$ has 15 or 16 digits for a normal double, and an output of the second case usually has one more. We call its last digit the \emph{extra digit}. It follows from $t$, which is a signed correction between $-5$ and $5$. If $t$ is negative, the extra digit is $10+t$ and the digits before it are those of $N-1$.

The double $1+3\cdot2^{-52}$ is an example. It has $c=2^{52}+3$, $e=-52$ and $k=-16$, so $S\approx0.2220$ and $y\approx1000000000000000.666$. The nearest integer is $N=1000000000000001$, with $d\approx-0.334$. Since $|d|$ exceeds $S/2\approx0.111$, the second case applies. The integer nearest to $10d\approx-3.34$ is $t=-3$. The digits are therefore those of $N-1$, followed by the extra digit 7. With the factor $10^{k}$ the output is \code{1.0000000000000007}.

We say that $N$ is \emph{accepted} if the first case applies. For a regular number, with
\begin{equation}
f=|d|-S/2
\end{equation}
this means that $f<0$, or that $f=0$ and $c$ is even. For a power of two with $d\ge0$, $S/4$ takes the place of $S/2$. The program first computes $N$ and then makes two decisions. The \emph{first decision} is whether $N$ is accepted, which depends on the sign of $f$. The \emph{second decision}, needed only if $N$ is not accepted, is the choice of $t$. In both, a \emph{tie} is a value that lies exactly on the boundary between the two outcomes, so $f=0$ in the first decision and $|10d-t|=\frac12$ in the second. A scalar program usually obtains all three from a product of a 64-bit and a 128-bit integer. The next section obtains them from floating-point operations.

\section{Algorithm}
\label{sec:algorithm}
\begin{figure}[t]
\centering
\begin{tikzpicture}[font=\footnotesize,>={Stealth[length=1.6mm]},b/.style={draw=black!55,rounded corners=1pt,align=center,minimum height=10.5mm,inner sep=3pt,text width=20.5mm},s/.style={font=\scriptsize,align=center,text=black!70}]
\node[b,fill=blue!7] (d) {\textbf{Decide}\\ $N$, $t$};
\node[b,fill=blue!7,right=5.5mm of d] (g) {\textbf{Digits}\\ 16 bytes each};
\node[b,fill=blue!7,right=5.5mm of g] (l) {\textbf{Lay out}\\ point, exponent};
\node[b,fill=orange!12,right=5.5mm of l] (w) {\textbf{Write}\\ one string};
\node[b,fill=blue!7,below=8mm of d] (x) {\textbf{Exact level}\\ three doubles};
\draw[->] (-1.75,0) -- (d) ;
\draw[->] (d) -- (g); \draw[->] (g) -- (l); \draw[->] (l) -- (w); \draw[->] (w.east) -- ++(5mm,0);
\draw[->] ([xshift=-2mm]d.south) -- node[left,s]{too close\\to call} ([xshift=-2mm]x.north);
\draw[->] ([xshift=2mm]x.north) -- ([xshift=2mm]d.south);
\node[s,below=1mm of g]{4 numbers\\per vector};
\node[s,below=1mm of l]{8 numbers\\per vector};
\node[s,below=1mm of w]{1 number\\per vector};
\end{tikzpicture}
\caption{The four stages. Each stage finishes a block of 64 numbers before the next one starts. The first three handle several numbers per vector. Only the last stage handles numbers one by one, because the position of a string depends on the lengths of all strings before it.}
\label{fig:pipeline}
\Description{A row of four boxes, decide, digits, lay out and write, with an extra box for the exact level attached to the decide box.}
\end{figure}
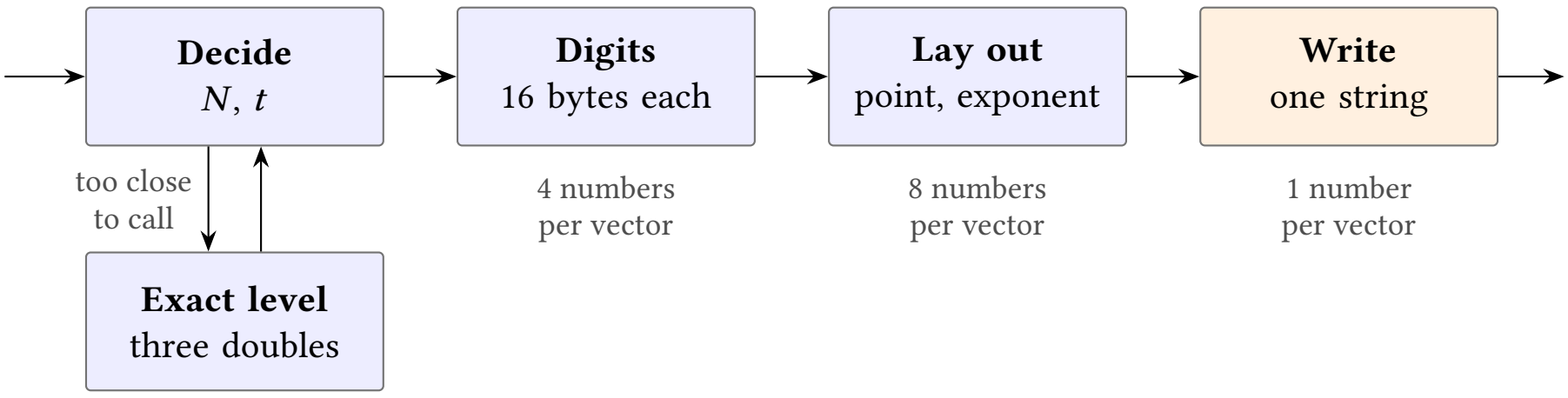

B\"uke cuts the array into blocks of 64 numbers and passes each block through the four stages of Figure~\ref{fig:pipeline}. A stage finishes the whole block before the next stage starts, and hands over its results in small arrays. This order serves two purposes. Most branches that depend on the data are taken once per block instead of once per number, and each stage can keep several vectors in flight, which hides the latency of its arithmetic. The description below is for double precision and 256-bit vectors. A vector holds four doubles, and much of the code works on two vectors, or eight numbers, which we call a \emph{group}. A block has eight groups. Section~\ref{sec:single} gives the changes for single precision.

\subsection{First level: two doubles}
\label{sec:fast}
The factor $S$ depends only on the exponent field of $v$. A table indexed by this field stores it as an unevaluated sum of two doubles, $S\approx S_h+S_l$, where $S_h$ is $S$ rounded to double precision and $S_l$ is the rounded remainder. The significand $c$ is an integer below $2^{53}$ and is exactly representable. Setting the exponent bits of $v$ to those of $2^{52}$ produces it with two logical instructions.

An FMA computes $ab+g$ with a single rounding. Adding $2^{52}$ to a nonnegative number rounds it to an integer, because doubles above $2^{52}$ have a spacing of at least one. The first level combines the two facts:
\begin{equation}
\begin{aligned}
N_0&=\RN(c\,S_h+2^{52})-2^{52}, & d_0&=\RN(c\,S_h-N_0),\\
d_1&=\RN(c\,S_l+d_0), & N&=N_0+\lfloor d_1\rceil,\qquad d=d_1-\lfloor d_1\rceil .
\end{aligned}
\end{equation}
Here $\RN$ denotes rounding to nearest and $\lfloor\cdot\rceil$ the nearest integer, which is again found by adding and subtracting a constant. The product $c\,S_h$ has up to 106 bits. The FMA in $d_0$ cancels its leading part against $N_0$ and returns what is left. If the product exceeds $2^{52}$, the sum in $N_0$ exceeds $2^{53}$, where the spacing is two. Then $N_0$ is the nearest even integer, which may differ by one from the nearest integer, and $\lfloor d_1\rceil$ corrects this. Three FMAs thus give the fraction that the decision needs. One more gives $f$, and two more give $t$ and the distance $h=|10d-t|$.

All these values carry small errors. The sign of $f$ is therefore used only if $|f|$ exceeds a threshold that is larger than the error, and $h$ is tested against $\frac12$ in the same way. A lane is \emph{uncertain} if
\begin{equation}
\label{eq:uncertain}
|f|<2^{-48}\qquad\text{or}\qquad f\ge 0\ \text{ and }\ h>\tfrac12-2^{-46} .
\end{equation}
Section~\ref{sec:correctness} shows that the true errors are below $2^{-52}$ and $2^{-49}$. For a power of two the first level tests $N$ against the interval $[y-S/4,\,y+S/4]$, which lies inside the true one. If $N$ is in it with the usual margin, $N$ is the output. Otherwise the lane is uncertain, and the exact level tests the true interval. The first level treats the smallest normal number in the same way.

One branch tests the uncertainty of a whole group. If any of its lanes is uncertain, all eight numbers go to the exact level. Section~\ref{sec:ties} reports how often this happens.

\subsection{Exact level: three doubles}
\label{sec:exact}
Uncertain lanes come in two kinds. Some values lie exactly on a boundary, and no additional precision could move them away from it. For $v=2^{54}+4$, the integer $N$ lies exactly on an end of the rounding interval, which is a tie of the first decision. The number $3\cdot 2^{-24}$ is 0.000000178813934326171875. It has 18 significant digits and lies exactly between the two candidates that end in 87 and 88, which is a tie of the second decision, and the even digit is taken. Other uncertain values are merely close to a boundary. The exact level has to tell the two kinds apart.

It repeats the computation with $S\approx S_h+S_l+S_q$, where the third double extends the precision to about 160 bits. The product is a sum of four doubles,
\begin{equation}
\label{eq:product}
\begin{aligned}
p&=\RN(c\,S_h), & p'&=c\,S_h-p,\\
q&=\RN(c\,S_l), & q'&=c\,S_l-q, & g&=\RN(c\,S_q+q'),
\end{aligned}
\end{equation}
where an FMA returns $p'$ and $q'$ exactly~\cite{muller2018handbook}. The integer part is then removed in two steps. In the following equations, $(x,x')$ denotes a rounded sum and its rounding error, which a few additions recover~\cite{dekker1971,ogita2005}:
\begin{equation}
\label{eq:reduce}
\begin{aligned}
N_0&=\RN(p+2^{52})-2^{52}, & (a,a')&=(p-N_0)+p',\\
(b,b')&=a+q, & \tau&=\RN\bigl(\RN(b'+a')+g\bigr),\\
N&=N_0+\lfloor b\rceil, & (d,d')&=(b-\lfloor b\rceil)+\tau .
\end{aligned}
\end{equation}
Now $y-N\approx d+d'$. The two comparisons use sums of two doubles as well. Let $\sigma$ be the sign of $d$. Let $\omega=\frac14$ if $v$ is a power of two and $d\ge0$, and $\omega=\frac12$ otherwise. Then
\begin{equation}
\label{eq:compare}
\begin{aligned}
f&=\RN(|d|-\omega S_h), & f'&=\RN(\sigma d'-\omega S_l),\\
z&=\RN(10\,d), \quad u=z-\lfloor z\rceil, & u'&=\RN\bigl(10\,d'+(10\,d-z)\bigr),
\end{aligned}
\end{equation}
where an FMA returns $10d-z$ exactly. The program accepts $N$ if $f<\RN(\theta_1-f')$. Up to the rounding of $u'$, the sum $u+u'$ is the signed distance of $10(d+d')$ from the integer $\lfloor z\rceil$. If its magnitude exceeds one half, $t$ is the next integer in the direction of $u$, and otherwise $t=\lfloor z\rceil$. The program tests this as $|u|-\frac12>\RN(\theta_2-u')$, where $u'$ is negated if $u$ is negative. The thresholds are $|\theta_1|=2^{-64}$ and $|\theta_2|=2^{-66}$. The first comparison thus tests how close $f$ is to zero, and the second how close $h$ is to $\frac12$. If the computed distance from a boundary is below the threshold, the value lies exactly \emph{on} the boundary, as Section~\ref{sec:correctness} proves, and the parity rules of Section~\ref{sec:background} apply. The code needs no branch for this. The threshold $\theta_1$ is positive for even $c$ and negative for odd $c$, and the parity of $\lfloor z\rceil$ sets the sign of $\theta_2$ in the same way.

The exact level also receives subnormal numbers. Their significand has no implicit leading bit, which the table entry for the lowest exponent corrects by a subtraction. When a block contains a subnormal number, the whole block is redone by the exact level, and the leading zeros of its significands are removed afterwards.

In some arrays ties are the common case. For example, a single-precision number between 512 and 1024 that is stored as a double is usually a tie in the second decision if its last bit is one. If more than half of the groups in a block were uncertain, B\"uke skips the first level for the next 15 blocks that would need it and sends them directly to the exact level. Then it tries the first level again. Blocks that are settled by the short first level of Section~\ref{sec:digits} do not count.

One case of the decision leaves the vector code. If a power of two does not accept $N$, the multiple of one tenth nearest to $y$ may lie outside the shorter lower half of the interval. B\"uke does not test this. Of the 2045 powers of two with a shorter lower half, 1365 do not accept $N$, and it passes them to scalar code. The scalar code also prints some powers of two that do accept $N$, namely those in the same block whose digits and point take more than 15 characters. It prints the integers up to $2^{63}$ among them itself and the others with \code{std::to\_chars}.

\subsection{Digits}
\label{sec:digits}
The decision leaves $N<2^{53}$ in each lane as a double. The next stage splits it into 16 decimal digits. Its first step separates the upper and lower eight digits, and again a floating-point operation replaces a wide integer product:
\begin{equation}
\label{eq:split}
\lfloor N/10^{8}\rfloor=\RN\bigl(N\cdot\RN(10^{-8})+2^{52}-\tfrac12\bigr)-2^{52}\qquad (N\ge 10^{8}).
\end{equation}
The constant $\RN(10^{-8})$ is slightly larger than $10^{-8}$, by a relative error of about $2\cdot10^{-17}$. For $N<2^{53}$ the product is therefore too large by less than $1.9\cdot 10^{-9}$. The fractional part of $N/10^8$ is a multiple of $10^{-8}$, so this error cannot carry the sum over the next rounding boundary. If $N$ is a multiple of $10^8$, the sum without the error would lie halfway between two integers. The error is then positive and moves it towards the right one, so the identity holds in every case. For smaller $N$, which arise only from zero and subnormal numbers, the rounded sum can fall just below $2^{52}$. A maximum with $2^{52}$ before the subtraction gives the correct result, zero.

The rest of the stage is the usual sequence of divisions by $10^4$, 100 and 10, done with multiplications by reciprocals in 32-bit and 16-bit lanes~\cite{champagne2026int}. The digits of four numbers are finished together. A byte comparison with zero then gives a 16-bit mask of the nonzero digits of each number, from which the next stage reads the position of the last one.

Many arrays do not need this stage in full. Prices and measurements often have at most seven significant digits, and then the lower eight digits of every $N$ are zero. B\"uke remembers for each block whether the extra digit was needed, and whether any of the lower eight digits was nonzero. If the last block needed no extra digit, the next one first tries a short first level that computes only $N$ and $f$. This attempt comes before the rule of Section~\ref{sec:exact} for the 15 blocks. Its result is kept only if $f<-2^{-48}$ in every lane, so that every $N$ is certainly accepted. Otherwise the block is decided again, by the full first level or, during those 15 blocks, by the exact level. In the same way, a digit stage for the upper eight digits alone is tried first if the lower eight were zero in the last block, and it is repeated in full if one of them is not zero now.

\subsection{Layout}
The third stage computes where the characters of each number go. It works on eight numbers per vector, because all of its quantities fit in 32 bits. From the exponent field it recomputes $k$ with one multiplication and one shift. From the digit mask it obtains the number of significant digits by converting the mask to a floating-point number and reading its exponent.

B\"uke follows \code{std::to\_chars} as published in C++17 to C++26 and implemented in the GNU library that we used. It chooses between fixed notation, such as \code{0.00025}, and scientific notation, such as \code{2.5e-04}. The shorter form wins, and fixed notation wins a tie. The working draft of the next standard selects the notation by the magnitude of the number instead~\cite{p3505}. Following it would replace the comparison of the two lengths in this stage. Large integers such as $2^{60}$, which are now printed in full, would then appear in scientific notation with their shortest digits, and the routine for them in the last stage would no longer be needed. The output is the same as that of the GNU library under the default settings of the processor. If a program makes the processor treat subnormal numbers as zero, \code{std::to\_chars} prints them as \code{0}, while B\"uke still prints their value. Both lengths are simple functions of the digit count and the decimal exponent, so the comparison takes a few integer instructions. The stage ends with the row of a shuffle table, the length of the digits with their point, the total length, the sign and the decimal exponent of each number.

\subsection{Writing}
The last stage visits the numbers one by one. For each it loads the 16 digits, or 8 if the short digit stage was sufficient, applies one byte shuffle that opens a gap for the decimal point and for leading zeros, combines the result with a row of constant characters (\code{0} and the point), and stores 32 bytes at the output position, or 16 bytes after the short digit stage. A table lookup by exponent supplies the text of the exponent, and one store writes the extra digit. The output position then advances by the length that the layout stage computed. Each separator is stored together with a minus sign behind it, which the next number overwrites if it is not negative. Apart from this and the addition, no step in this stage depends on the previous number.

Some numbers need extra work here, in addition to the powers of two mentioned above. When it is not longer than scientific notation, \code{std::to\_chars} prints an integer above $2^{53}$ in full, with all of its digits and not only the shortest ones. A separate scalar routine prints those from $10^{16}$ up to $2^{64}$, and \code{std::to\_chars} prints the larger ones.

Numerical libraries mark missing values as not-a-number (NaN), so these occur in many arrays. NaNs and infinities stay in their lanes. Their table entries give $N=0$ and $t=0$ in both levels. After the layout stage, a vector test finds them and gives them the length of their text. It runs only if the block has scientific notation, which these values always appear to need, or went through the exact level. The last stage then copies \code{nan} or \code{inf} from the table that holds the texts of the exponents.

\subsection{Arrays with many zeros}
\label{sec:zeros}
Zero has a special role in numerical arrays. Sparse data contains long runs of it, and a scalar library handles it with one test before doing any arithmetic. In a vector writer a zero costs as much as any other number, because its lane runs through all stages. An array of zeros is thus the worst case for the comparison between the two approaches.

B\"uke treats this case with a second mode. The layout stage reports whether a block contains zeros, and B\"uke then counts them. If more than one third of a block is zero, it enters a mode in which it first removes the zeros. It compares 16 numbers with zero at a time, copies the nonzero ones to a dense buffer, and records before each of them how many zeros were skipped. The dense buffer goes through the same four stages. In the last stage, the recorded count tells how many copies of \code{0} and separator to write before the number, and these are stored 16 at a time from a constant vector. Runs of zeros between buffers are handled in the same way. Whenever the buffer is full, with $K=64$ numbers, or 32 in short arrays, B\"uke checks how many numbers it has read to fill it. If there were fewer than $1.5K$, about one third of them or less were zeros, and it returns to the normal mode. We chose the share of one third with measurements on the desktop processor, on arrays from another random seed than those of Section~\ref{sec:evaluation}. Constants of this kind, such as the block size and the number of 15 blocks above, affect only the time. Negative zero is printed as \code{-0} and is treated as an ordinary number. In double precision, the count that starts the mode includes only positive zeros, and a block with subnormal numbers does not start it. In single precision, the count also includes negative zeros and subnormal numbers.

\subsection{Short arrays}
Blocks need enough numbers to fill the vectors. An array of at most six numbers is printed by a scalar routine that decides with the integer product and leaves values very close to a tie to \code{std::to\_chars}. In double precision, arrays of up to 128 numbers use blocks of 32. An incomplete last vector is filled with ones whose output is discarded.

\subsection{Single precision}
\label{sec:single}
Single precision follows the same plan with eight lanes. The first level uses pairs of single-precision numbers and the thresholds $1.5\cdot2^{-22}$ for $f$ and $2^{-19}$ for $h$. For 32 exponents $S$ is a single-precision number with a denominator of at most $2^{23}$. The table marks them with $S_l=0$. For these the FMAs return $d$ and $10d-t$ without error, and the rounding that produces $t$ takes the even integer at a tie, as the rule demands. The test of $h$ therefore needs no margin in such a lane, and $h\le\frac12$ suffices. For the exact level, double precision is wide enough. The smallest nonzero distances to the two boundaries are above $2^{-32.07}$ and $2^{-32.73}$, and one step with a pair of doubles leaves an ample margin. We give no error bounds for this version. It rests on a test of all finite single-precision numbers, each of them also alone among numbers that the first level settles and among numbers that need the exact level (Section~\ref{sec:tests}). Here $N$ is below $2^{24}$ and has at most eight digits, so the digit stage is half as long and is merged with the layout stage. Subnormal numbers are printed one at a time.

\subsection{Software}
\label{sec:software}
The algorithm is available as the library \code{buke}, written in C++20. Its main function takes an array of doubles or floats, its length, an output buffer and a separator, writes every number followed by the separator, and returns the number of bytes. The buffer must have room for 31 bytes beyond the output, because the last stage stores whole vectors. A second function writes nothing beyond the output and passes the final 32 numbers through a local buffer. Two more write a matrix of doubles as lines of text or as a JSON array of arrays, without interrupting the blocks at the ends of rows. They do not use the mode for zeros.

The package contains the algorithm twice. The vector version uses compiler intrinsics for AVX2, FMA and the bit-manipulation instructions of x86-64. The portable version is written in standard C++ and converts one number at a time, with \code{std::fma} as its only special operation. For doubles it evaluates the same two levels of the decision, with one difference. In the first level it rounds $10d$ before it takes the nearest integer $t$, while the vector version obtains $t$ with a single rounding. The two can differ only next to a tie, where the threshold for $h$ leaves the choice to the exact level. For single precision it decides in one step with doubles. The portable version replaces the vector version on other processors and is the easier one to read. It is not faster than the C++ library: in our benchmark it takes about as long as \code{std::to\_chars} for most sets, and two to three times as long for small integers stored as doubles. The tests apply to both. The compiler options choose between them, so a program that is to run on processors with and without AVX2 has to make this choice itself.

For doubles, the factors $S$ take 32\,KB for the first level, 64\,KB for the exact level and 32\,KB for the scalar routine of short arrays. For single precision they take 8\,KB together. An array touches only the entries of the exponents that it contains.

\section{Correctness}
\label{sec:correctness}
The rule in Proposition~\ref{prop:rule} is exact, but the program evaluates it in finite precision. This section shows that the finite precision never changes the outcome. The argument has two halves. The first finds how close a scaled value can come to a decision boundary without lying on it. The second bounds the error of the computed distances. The proof covers the two decisions in double precision. The split in~(\ref{eq:split}) was justified above. The remaining work on the digits, the layout and the writing is covered by the tests of Section~\ref{sec:tests}. Both halves were evaluated for all 2047 exponent fields of finite numbers with exact rational arithmetic, by short programs that are part of the software package.

\subsection{Distances to the boundaries}
The ends of the rounding interval are $y\pm S/2=(2c\pm1)S/2$. The first decision asks on which side of the integer $N$ such an end lies, and a tie means that the end is an integer. The second decision rounds $10cS$, so its boundary is a half-integer. For a fixed exponent $S$ is a fixed rational number, and $c$ runs over an interval of integers. In both decisions the sequence has the form $(Ax+B)/M$ with fixed integers $A$, $B$, $M$ and $x=0,\dots,n-1$. The number of its members whose distance from the nearest integer is at most $m/M$, for an integer $0\le m<M/2$, is
\begin{equation}
n+\sum_{x=0}^{n-1}\left(\left\lfloor\frac{Ax+B+m}{M}\right\rfloor-\left\lfloor\frac{Ax+B-m-1+M}{M}\right\rfloor\right).
\end{equation}
Sums of this kind can be evaluated in logarithmic time by the steps of the Euclidean algorithm, which also underlies related searches for the hardest cases of rounding~\cite{lefevre2005} and base conversion~\cite{mushtak2023,cox2026proof}. The value for $m=0$ is the number of ties, and a binary search for the smallest $m$ that raises the count gives the smallest nonzero distance. The second decision has no such $m$ for $-2\le e\le3$. There $10S$ is a multiple of $\frac12$, so $10cS$ lies either on a boundary or midway between two boundaries.

\begin{prop}
\label{prop:gap}
For all finite doubles, the following hold.
\begin{enumerate}
\item If $(2c\pm1)S/2$ is not an integer, its distance to the nearest integer is at least $2^{-62.90}$.
\item If $10cS-\frac12$ is not an integer, its distance to the nearest integer is at least $2^{-64.55}$.
\end{enumerate}
\end{prop}

The two minima are the results of the exact search over all exponents, rounded down. Exact boundary cases occur for only 75 of the exponent fields in the first decision and for 76 in the second. For a power of two, the lower end of the interval is at $(4c-1)S/4$ instead. This number is never an integer, and over all exponents its distance to the nearest integer is at least $2^{-9.06}$.

\subsection{Error of the computed distances}
Table~\ref{tab:bounds} lists the bounds for the two levels. They assume that every operation rounds to nearest and that the compiler does not merge a multiplication and an addition into an FMA on its own. Rounding to nearest is the default mode of the processor. If the caller has set another mode, each function of the library switches to it and restores the old one at the end. The package is compiled with \code{-ffp-contract=off} for the second reason. With rounding to nearest, an operation whose result has magnitude at most $X$ has an error of at most half a unit in the last place of $X$. For every exponent field, a program reads the table entries from the source code of the package, adds these errors, and takes the maximum over the fields.

Table~\ref{tab:terms} lists the errors that enter $d$ and $f$. Those of $h$ follow from them. In the first level, the integer steps are exact. The sum $c\,S_h+2^{52}$ can exceed $2^{53}$, but then the rounded sum is an even integer, and subtracting $2^{52}$ is still exact. The five errors of $f$ do not reach their maxima at the same exponent. The program therefore adds them for each exponent and then takes the maximum, which gives the $2^{-52.01}$ of Table~\ref{tab:bounds}. For $h$ the error of $d$ is multiplied by ten and one rounding is added.

In the exact level, the primed terms in (\ref{eq:product}) and (\ref{eq:reduce}) are the exact rounding errors of $p$, $q$, $a$ and $b$. For $b$ the general form of the error-free addition is used, which holds for any two operands. For $a$ the short form is used. It is valid because $p-N_0$ is zero or at least one unit in the last place of $p$, and $p'$ is at most half of this unit. The same short form gives $(d,d')$. It is exact if $|b-\lfloor b\rceil|\ge|\tau|$. Otherwise both terms are below $2^{-51}$, because $\tau$ is. The rounding error of $d$ then still cancels in $d+d'$, because $d'$ is computed from the rounded $d$. Only the two subtractions that give $d'$ add errors, and the row for $(d,d')$ in Table~\ref{tab:terms} contains these two roundings. The high part of $f$ is rounded too. If $|f|\ge2^{-49}$, the low part $f'$, which is below $2^{-50}$, cannot change the sign, and the program needs only the sign. If $|f|<2^{-49}$, the rounding error of $f$ is at most $2^{-103}$ and is included in the bound. For $h$ the error of $d$ is again multiplied by ten, and three roundings of values below $2^{-46}$ are added.

\begin{table}[t]
\caption{The errors that enter the bounds of Table~\ref{tab:bounds}, as maxima over all exponent fields. The errors of $d$ also enter $f$ and, multiplied by ten, $h$. The rest of $S$ is the part that the table of the level does not hold.}
\label{tab:terms}
\footnotesize
\begin{tabular}{lllll}
\toprule
Level & Enters & Source & Reason & Error at most\\
\midrule
First & $d$ & rounding of $d_0$ & exact, or $|d_0|\le\frac12$ & $2^{-55}$\\
 & $d$ & rounding of $d_1$ & $|d_1|<2$ & $2^{-53}$\\
 & $d$ & rest of $S$ & multiplied by $c<2^{53}$ & $2^{-55.02}$\\
 & $f$ & $S_h/2$ in place of $S/2$ & $S<1$ & $2^{-55}$\\
 & $f$ & rounding of $f$ & $|f|\le1$ & $2^{-54}$\\
\midrule
Exact & $d$ & rounding of $g$ & $|g|<2^{-54}$ & $2^{-108}$\\
 & $d$ & rounding of $b'+a'$ & sum below $2^{-51}$ & $2^{-105}$\\
 & $d$ & rounding of $\tau$ & $|\tau|<2^{-51}$ & $2^{-105}$\\
 & $d$ & $(d,d')$ & exact, or two roundings below $2^{-50}$ & $2^{-103}$\\
 & $d$ & rest of $S$ & multiplied by $c<2^{53}$ & $2^{-109}$\\
 & $f$ & low part of $f$ & two roundings below $2^{-49}$ & $2^{-102}$\\
 & $f$ & high part of $f$ & below $2^{-49}$ when it matters & $2^{-103}$\\
 & $f$ & rest of $S/2$ & not multiplied by $c$ & $2^{-109}$\\
\bottomrule
\end{tabular}
\end{table}

The integer $N$ is chosen before the last corrections are added. In the exact level it follows from $b$ alone, which differs from $y-N_0$ by less than $2^{-50}$, and in the first level from $d_1$, whose error is smaller. In both levels, the computed $N$ is thus the integer nearest to $y$, or $y$ lies within $2^{-50}$ of the midpoint between two integers.

\begin{table}[t]
\caption{Error bounds and thresholds of the two decision levels. The errors are maxima and the distances minima over all exponent fields. The boundary is 0 for $f$ and $\frac12$ for $h$. The first level trusts a computed distance only above the threshold, which is larger than the error. The exact level takes a computed distance below the threshold for a tie. This is right because the threshold is larger than the error, and the smallest nonzero distance is larger than the sum of both.}
\label{tab:bounds}
\begin{tabular}{llccc}
\toprule
Level & Quantity & Error at most & Threshold & Smallest nonzero distance\\
\midrule
First & $f$ & $2^{-52.01}$ & $2^{-48}$ & not needed\\
 & $h=|10d-t|$ & $2^{-49.30}$ & $2^{-46}$ & not needed\\
Exact & $f$ & $2^{-100.82}\,^{*}$ & $2^{-64}$ & $2^{-62.90}$\\
 & $h=|10d-t|$ & $2^{-97.70}$ & $2^{-66}$ & $2^{-64.55}$\\
\bottomrule
\multicolumn{5}{l}{\footnotesize$^{*}$For $|f|<2^{-49}$. For larger $|f|$ the sign is right.}
\end{tabular}
\end{table}

\begin{prop}
\label{prop:correct}
For every finite double, the two levels together yield $N$ and $t$ as in Proposition~\ref{prop:rule}, or another pair with the same decimal, or identify the number as a power of two for which $N$ is not accepted.
\end{prop}
\begin{proof}
Suppose first that the computed $N$ is the integer nearest to $y$. If condition~(\ref{eq:uncertain}) does not hold for a lane, then the computed $|f|$ is at least $2^{-48}$ and its error is below $2^{-52}$, so its sign is right. The same holds for the distance of $10d$ to a half-integer whenever $t$ is used. If the condition holds, the exact level decides. A true boundary value has a computed distance below $2^{-97}$, which is under both thresholds, and is treated as a tie. By Proposition~\ref{prop:gap}, any other value is at least $2^{-62.90}$ or $2^{-64.55}$ away. After subtracting the error it is still above the thresholds $2^{-64}$ and $2^{-66}$, so it is never taken for a tie, and its sign is right. The lower end of the interval of a power of two is farther away still. For a power of two that accepts $N$, the first case of Proposition~\ref{prop:rule} applies, as shown after its proof.

If the computed $N$ is not the nearest integer, then $y$ is within $2^{-50}$ of the midpoint between two integers, as shown above. Neither of the two is then accepted, because $|d|$ is close to $\frac12$ and $\frac12-\frac S2$ is at least $2^{-10.91}$ for all exponents. Replacing $N$ by $N+1$ lowers $10d$ by 10. Rounding with ties to even then lowers $t$ by 10 as well, so $10N+t$ and the output do not change.
\end{proof}

The choice between the paths depends on the preceding blocks, but the output does not. The exact level gives the right result for every number, and so does the first level for every normal number and every zero that it does not mark as uncertain. A block with subnormal numbers is recognized by their exponent field and always redone by the exact level. The short first level and the short digit stage are used only if a test of the current block shows that nothing was left out, and the mode for zeros only removes zeros and writes them again. What B\"uke remembers from earlier blocks thus affects the time and not the text.

The scalar routine for short arrays needs a separate argument, because it compares integers. Let $F$ be the fractional part of $y$ and $H$ the half-width $S/2$, both in units of $2^{-64}$. The table stores $S\cdot 2^{128}$ rounded up, for some exponents one more than the exact integer. The routine therefore obtains $\lfloor F+\alpha\rfloor$ and $\lfloor H+\beta\rfloor$ with $0\le\alpha,\beta<2^{-10}$. Their comparison is right whenever the true distance exceeds $2+2^{-10}$ units, and by Proposition~\ref{prop:gap} every nonzero distance is at least 2.14 units. A tie remains. At the lower end of the interval it means $F=H$, and the two integers are equal. At the upper end it means $F+H=2^{64}$, and since neither value is an integer, the two integers add up to $2^{64}-1$. The routine adds one to the half-width when $c$ is even. In both cases this accepts $N$ for even $c$ and rejects it for odd $c$. The argument needs that $\alpha$ and $\beta$ do not carry $F$ or $H$ over an integer, which holds for all 75 exponents that have ties. In the second decision the routine accepts its own result only at a distance of more than 64 units from a tie, while the error is below 11.

The bounds were derived by hand and evaluated by a program, without a proof assistant.

\subsection{Tests}
\label{sec:tests}
The tests of the package compare the output byte for byte with that of \code{std::to\_chars}, for the vector version, the scalar routine for short arrays, the functions for matrices, the function that respects the end of the buffer, and the portable version. They also verify that nothing outside the permitted range of the buffer is written. For double precision, every number in the second to fourth of the sets below is in addition forced through the exact level of both versions, except for the zeros, infinities and large integers that the portable version handles before the decision. No difference was found in any of the following.
\begin{itemize}
\item All $2^{32}$ bit patterns of single precision, in arrays of consecutive patterns and also each one alone in a vector, among numbers that the first level settles and among numbers that need the exact level.
\item 693\,098 doubles from two independent generators that search, for every exponent, for the significands closest to a decision boundary. The set includes exact ties and the neighbours of the values found. Each of these numbers was also placed alone among short, long and zero values, because B\"uke chooses its path from the preceding numbers.
\item 846\,990 doubles that cover the 64 neighbours on each side of every power of two, all combinations of the number of digits and the decimal exponent, and integers near the limits between the two notations.
\item \nTestCount{} random doubles of nine kinds, among them arbitrary bit patterns, short decimals, integers, widened single-precision numbers, subnormal numbers and zeros.
\item \nTestSeq{} random arrays whose blocks change between kinds of numbers, with \nTestSeqNumbers{} numbers in total, in both precisions. They exercise what B\"uke remembers from one block to the next. A further 7776 arrays of each precision contain every order of three blocks of six kinds, with full and incomplete blocks. Before each array the output buffer is filled with a byte that never occurs in the text, so that a character that was left unwritten is noticed.
\end{itemize}
Further tests vary the array length, the separator, the runs of zeros, the shape and content of matrices and the rounding mode of the caller, mix NaNs and infinities with other numbers, and place the arrays directly next to memory pages without access rights. Table~\ref{tab:tests} shows which tests ran on which machine. All of them are programs of the package. Its command \code{make check} runs a selection in about a minute, and the manual gives the calls for the full numbers. On the desktop processor of Section~\ref{sec:evaluation}, the package passes them with GCC 13.3 and Clang 18.1, for two target processors of the vector version and for the portable version, and with the address and undefined-behaviour sanitizers of GCC. On the Apple processor (64-bit ARM, Apple Clang 21, macOS 26.5), \code{std::to\_chars} came from a different standard library, libc++. For RISC-V, the package compiles without warnings but has not been run.

\begin{table}[t]
\caption{Tests on the three kinds of machines. The servers are those of Section~\ref{sec:cpus}. A dash marks tests that were written after the runs on that machine. The runs on the Apple processor used an earlier version of the package.}
\label{tab:tests}
\footnotesize
\begin{tabular}{lccc}
\toprule
 & Desktop & Four servers & Apple M1 Pro\\
\midrule
Version & vector, portable & vector & portable\\
Hard and systematic doubles, lengths, zeros, matrices, buffer ends & yes & yes & yes\\
All $2^{32}$ single-precision patterns & yes & yes & yes\\
Random numbers of each type & 2 billion & 1 billion & 300 million\\
Arrays with changing kinds, of each type & 20 million & 10 million & --\\
Isolated single-precision numbers, orders of three blocks, & & &\\
\quad matrices with changing content, rounding modes, & & &\\
\quad NaNs and infinities among other numbers & yes & yes & --\\
\bottomrule
\end{tabular}
\end{table}

The arrays with changing kinds were added because an earlier double-precision version could take the extra digit from the preceding block when the kind changed between blocks. We corrected this error. The portable code did not have it.

\section{Evaluation}
\label{sec:evaluation}
Pairs of factors in this section give the performance core first and the efficient core second.

\subsection{Setup}
\textbf{Processor.} Unless stated otherwise, the measurements up to Section~\ref{sec:cpus} ran on one thread of an Intel Core Ultra 7 270K Plus under Linux (WSL). This processor has two kinds of cores. The performance core (P-core) and the efficient core (E-core) execute the same AVX2 instructions but differ in how many they complete per cycle, so we report them separately. The processor has no AVX-512, and the AVX-512 code of xjb was therefore not used. Section~\ref{sec:cpus} repeats the measurements on four server processors, three of them with AVX-512.

\textbf{Libraries.} We compare with \.Zmij~\cite{zverovich2026zmij}, xjb~\cite{xjbcode2026} and fff~\cite{gen7402026}, the three fastest libraries we know of. Compiler options matter for them. \.Zmij, for example, uses only SSE2 unless the target architecture is given. We therefore built each library with options tuned for the processor, with GCC 13.3 and Clang 18, as a separate library and inlined into the calling loop, and included the variants of xjb that its repository provides. \.Zmij was also built with the options of its authors. The library fff consists of header files only, so all its builds are inlined. It offers a function that preserves the buffer behind the text and a faster one that may overwrite it, and we built both. This makes 27 builds, nine of \.Zmij, eleven of xjb and seven of fff. For every data set and core we take the fastest of the 27, separately for the shortest and for the median times. In all measurements, B\"uke means the vector version of the package, one binary built with GCC 13.3 and the options \code{-O3 -march=alderlake}. For the division of the time among the stages (Table~\ref{tab:stages}) and for the experiments that replace the decision, the same source was compiled with time stamps or with another decision stage.

\textbf{Further baselines.} \code{std::to\_chars} of the GNU library is the reference for the output format. We also wrote several programs of our own for comparison and report the fastest of them as the \emph{tuned baseline}. They comprise our own versions of the algorithms of \.Zmij and xjb, a scalar version of our stage structure that makes the decision with integer products, and a shortcut for decimals with few digits. The shortcut multiplies a number by a small power of ten, rounds, and checks that dividing returns the same number, an idea used in floating-point compression~\cite{afroozeh2023alp}. One version of it tests four numbers at a time with vector instructions and is the fastest baseline for most sets of short decimals. The shortcut always uses fixed notation, so a few numbers differ in form from \code{std::to\_chars}, such as \code{800000} in place of \code{8e+05}. All other baselines produced the same bytes as \code{std::to\_chars} on the arrays that were timed. On the desktop processor these baselines were compiled with both compilers, and the faster result counts. B\"uke was compiled with GCC only.

\textbf{Method.} Each program converts the same array into the same buffer. One measurement converts an array of 4096 numbers three times in a row, so the data and the tables are in the cache and the branch predictors have seen the array. For the experiments with shorter arrays, the 4096 numbers are cut into pieces of the given length, and each piece is converted by a call of its own. Numbers that do not fill a last piece are left out. Arrays of more than 8000 numbers are converted once per measurement. Before each measurement the program runs once without being timed. The order of the programs is random in each round. Each experiment has 14 to 40 rounds and was repeated five times. A round visits both types of core. The operating system can move the thread to the other type of core. A measurement during which this happens is discarded. One that ran completely on the other type of core counts for that type. In both cases the main program repeats the attempt, at most three times. A program can thus have a few more measurements than rounds. On the P-core at least 90\% of the rounds remain in every case. On the E-core other jobs on the machine sometimes left fewer. The tables and the text use 68\,705 combinations of data set, program and repetition on this core. In 384 of them at most half of the rounds remained, and in 15 further ones, none of them of B\"uke, no measurement remained. The median is then taken over the other repetitions. Without all these cases, no mean factor would change by more than 0.001 for the shortest times and 0.01 for the median times. We ran the experiments with long arrays and with new data (Section~\ref{sec:stream}) a second time in double precision, and the mean factors changed by at most 0.08. We also repeated the three experiments with most of the missing measurements once and report the more complete run of each. The times of the stages (Table~\ref{tab:stages}) come from a single run, as the fastest of 300 rounds. Other jobs were running on the machine and slowed down some of the rounds. We therefore take the shortest time over the rounds of a repetition, and then the median over the five repetitions. The median of an even number of rounds is the larger of the two middle values. The shortest time favours a program whose time varies more from round to round, so the tables also give the speedup computed in the same way from the median time of the rounds. The type of the core is identified before and after each measurement from instruction timings. Averages over data sets are geometric means.

\textbf{Availability.} The directory \code{comparison} of the package contains the programs that made the measurements: the tuned baselines, the generators of the data sets, the variants of the decision stage, a script that extracts the real arrays, and the measured times. The three libraries are not included. We used commit \code{69bbda0} of \.Zmij, commit \code{455270a} of xjb and commit \code{0a06df4} of fff. The package will be released under the MIT license.

\textbf{Output format.} \.Zmij and xjb differ from \code{std::to\_chars} in small matters of format. For example, xjb appends \code{.0} to integers. The output of fff was the same as that of \code{std::to\_chars} on all arrays that were timed. A comparison with programs that write exactly the same bytes as B\"uke is thus possible with fff and with the tuned baselines, which include the algorithms of the other two libraries with the output format of \code{std::to\_chars}. We give it next to the comparison with the libraries.

\subsection{Synthetic data}
Table~\ref{tab:double} gives the time per number for arrays of 4096 doubles. The first nine data sets were fixed before the libraries were measured and enter the mean. They range from numbers with few digits (prices with two decimals, coordinates with five, integers from 0 to 999\,999) through sums of uniform random numbers, multiples of $\frac17$, widened single-precision numbers and exponentials to uniformly random bit patterns. The mixed set draws each number from one of five kinds, one of which is zero.

\begin{table}[t]
\caption{Time per number in nanoseconds for arrays of 4096 doubles. Each library column shows its fastest build. The last two columns of each half give the speedup over the fastest library build, from the shortest times (min) and from the median times (med).}
\label{tab:double}
\scriptsize\setlength{\tabcolsep}{2.5pt}
\begin{tabular}{l rrrrrrrr @{\hspace{6pt}} rrrrrrrr}
\toprule
 & \multicolumn{8}{c}{Performance core} & \multicolumn{8}{c}{Efficient core}\\
\cmidrule(r{6pt}){2-9}\cmidrule{10-17}
 & & & & tuned & \code{to\_} & & \multicolumn{2}{c@{\hspace{6pt}}}{speedup} & & & & tuned & \code{to\_} & & \multicolumn{2}{c}{speedup}\\
Data set & \.Zmij & xjb & fff & base & \code{chars} & B\"uke & min & med & \.Zmij & xjb & fff & base & \code{chars} & B\"uke & min & med\\
\midrule
\input{uretilen/double.tex} 
\bottomrule
\end{tabular}
\end{table}

B\"uke needs \nDblNsP\,ns per number on the P-core and \nDblNsE\,ns on the E-core. It is \nDblLibP{} and \nDblLibE{} times as fast as the fastest library build, and \nDblStdP{} and \nDblStdE{} times as fast as \code{std::to\_chars}. If the fastest library build is chosen in each of the five repetitions separately, the factors range from \nRepLoP{} to \nRepHiP{} and from \nRepLoE{} to \nRepHiE. With median times the factors are \nDblMedP{} and \nDblMedE. On average, the median time of B\"uke on the P-core is about 10\% longer than its shortest time, while the difference is 1 to 2\% for \.Zmij and xjb and 3 to 5\% for fff. On the E-core it is about 1\% for B\"uke and at most 5\% for the libraries. A second set of random arrays gave \nDblSeedLibP{} and \nDblSeedLibE. Against the fastest program that writes the same bytes as B\"uke, fff or a tuned baseline, the factors are \nDblExaP{} and \nDblExaE.

B\"uke is fastest where numbers are short, because it then skips the extra digit and half of the digit stage. \.Zmij and xjb take about the same time for all data sets. The time of fff depends on the data. It is the fastest library on four of the nine sets (price, coordinate, integer and sevenths) and the slowest on the other five. If \.Zmij and xjb were the only libraries, the mean factors would be \nDblOldP{} and \nDblOldE. For the three sets with short numbers (price, coordinate and integer) the mean factors are \nDblShortLibP{} and \nDblShortLibE, for the other six \nDblOtherLibP{} and \nDblOtherLibE. Against the fastest of all these programs for each data set, libraries and tuned baselines together, the factors are \nDblAllP{} and \nDblAllE.

The three rows below the mean isolate special numbers. Dyadic fractions with few bits have short exact decimals, and B\"uke keeps its advantage on them. Integers above $2^{53}$ and subnormal numbers need the scalar or the exact routines in every block. On integers of this size B\"uke is \nBigIntLibP{} times as fast on the P-core and slower on the E-core (\nBigIntLibE). On arrays that consist only of subnormal numbers it is slower on both cores (\nSubnLibP{} and \nSubnLibE).

\subsection{Ties}
\label{sec:ties}
How often the exact level is needed depends on the data. We counted it with 200 arrays per data set. In seven of the nine sets of the mean, none of the 819\,200 numbers went there. The share was \nShareWide\% for the widened single-precision numbers and \nShareBits\% for the random bit patterns. Of these \nShareBits{} percentage points, \nShareBitsSub{} are due to blocks that contain a subnormal number. Among the sixteen real arrays of Section~\ref{sec:real}, fifteen never used the exact level. In the array of stock prices, \nShareStocks\% of the numbers went through it. These counts include the numbers that share a group or a block with an uncertain one.

Table~\ref{tab:ties} shows sets with ties, which are frequent in all of them but the first. Four of them are single-precision numbers stored as doubles, with different ranges of values, and the last one consists of integers between $10^{16}$ and $10^{18}$. The shares are again those of 200 arrays, and the times are those of the first of them. On the P-core B\"uke remains at least 1.5 times as fast as the libraries on the four single-precision sets, even when nearly all numbers need the exact level, and is about level with them on the integers. On the E-core the exact level costs more. On the two sets in which nearly all single-precision numbers need it, B\"uke and the fastest library are about level. An earlier series of measurements, in which fff took less time, gave 0.94 and 0.87 for them. The integers take longer than in the libraries.

\begin{table}[t]
\caption{Arrays of 4096 doubles with ties. The first column gives the share of numbers that go through the exact level, the others the time per number in nanoseconds of the fastest library and of B\"uke, and the speedup as in Table~\ref{tab:double}.}
\label{tab:ties}
\footnotesize
\begin{tabular}{l r @{\hspace{12pt}} rrrr @{\hspace{12pt}} rrrr}
\toprule
 & exact & \multicolumn{4}{c}{Performance core} & \multicolumn{4}{c}{Efficient core}\\
\cmidrule(r{12pt}){3-6}\cmidrule{7-10}
Data set & level & library & B\"uke & min & med & library & B\"uke & min & med\\
\midrule
\input{uretilen/ties.tex} 
\bottomrule
\end{tabular}
\end{table}

\subsection{Where the time goes}
\label{sec:stages}
Table~\ref{tab:stages} divides the time among the four stages. For prices and integers, the P-core spends about two cycles per number in each stage. Random bit patterns, most of which need 16 or 17 digits and an exponent, more than double the instruction count. The decision takes the largest share on the E-core, and the last stage, the only one that is not parallel across numbers, takes about a third of the time on the P-core for the random bit patterns.

\begin{table}[t]
\caption{Instructions and core cycles per number in each stage, for arrays of 2048 doubles. The blocks have 256 numbers here instead of 64, because each reading of the time stamp between two stages takes about 20 cycles, and longer blocks spread this cost over more numbers.}
\label{tab:stages}
\footnotesize
\begin{tabular}{l r rrrrr @{\hspace{12pt}} rrrrr}
\toprule
 & & \multicolumn{5}{c}{Performance core} & \multicolumn{5}{c}{Efficient core}\\
\cmidrule(r{12pt}){3-7}\cmidrule{8-12}
Data set & Instr. & decide & digits & layout & write & total & decide & digits & layout & write & total\\
\midrule
\input{uretilen/stages.tex} 
\bottomrule
\end{tabular}
\end{table}

Four experiments replace the decision and leave the other stages as they are. They show how much longer the whole conversion takes without the vector lanes or without the floating-point form of this stage. The factors are means over four data sets with long numbers (sum, widened single, exponential and random bits), whose blocks need the full first level. When the scalar integer product replaces the vector decision, the time grows by a factor of \nAblScalarP{} on the P-core and \nAblScalarE{} on the E-core. The wide product can also be computed in vector lanes. Built from 32-bit pieces with AVX2, it makes B\"uke slower by factors of \nAblIntP{} and \nAblIntE. With the 52-bit products of AVX-IFMA, which this processor has but many AVX2 processors lack, the factors are \nAblIfmaP{} and \nAblIfmaE. The variants with integer products also convert $N$ to a double for the later stages. A program designed around integers would avoid this step, so these factors slightly overstate the advantage of the floating-point decision. The comparison is not affected by the paths of Section~\ref{sec:algorithm}. No block of these four sets was settled by the short first level, and the vector variants send the same number of groups to the exact level. The floating-point decision needs only AVX2 and FMA. It adds more for the three sets with short numbers (price, coordinate and integer), where the remaining stages take less time. There the vector products make B\"uke slower by \nAblShortMin\% to \nAblShortMax\%, depending on the set, the processor (Section~\ref{sec:cpus}) and the width of the products. In all these cases, keeping the numbers in vector lanes gives the larger part of the gain, and the floating-point form adds the rest. When every number goes through the exact level, the time grows by factors of \nAblExactP{} and \nAblExactE.

\subsection{Array length}
\begin{figure}[t]
\centering\includegraphics{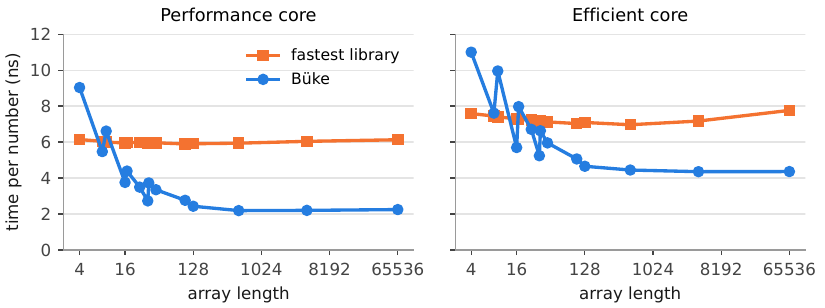}
\caption{Time per number against array length, geometric mean of the nine data sets. At 9, 17, 25, 33 and 41 numbers the last group holds only one number.}
\label{fig:length}
\Description{Two line charts. The time of the fastest library stays near 6 nanoseconds on the performance core and 7 on the efficient core for all lengths. The time of B\"uke falls with the length to about 2.2 nanoseconds on the performance core and 4.3 on the efficient core.}
\end{figure}

Figure~\ref{fig:length} shows the influence of the array length for the nine data sets. The libraries convert one number at a time, and their time hardly changes. B\"uke pays a fixed cost per call and per block. Table~\ref{tab:length} gives the factors. At 4 numbers B\"uke runs its scalar routine, and the libraries are faster. At 8 numbers B\"uke is ahead of them on average on the P-core and about level on the E-core. At 16 numbers it is on average ahead of all other programs on both cores. Lengths that are not a multiple of eight pay for the unused lanes, which is why 9, 17 and 33 numbers do worse than 8, 16 and 32. On the E-core the libraries are still faster at 17, and B\"uke is ahead of them by \nDblTwentyfiveLibE{} times at 25. On average, the method thus pays off from 16 numbers on if the length is a multiple of eight, and otherwise at every length that we measured from 25 on. Beyond a few thousand numbers the factors over the libraries change little on the P-core and still grow slightly on the E-core.

\begin{table}[t]
\caption{Speedup for different array lengths, geometric mean of the nine data sets, over the fastest library build and over the fastest of all programs for each data set, tuned baselines included. The column for 4096 numbers is the experiment of Table~\ref{tab:double}. The others use a second random seed, with which 4096 numbers give \nDblSeedLibP{} and \nDblSeedLibE{} over the libraries.}
\label{tab:length}
\footnotesize
\begin{tabular}{ll rrrrrrrrrrr}
\toprule
 & & \multicolumn{11}{c}{Numbers in the array}\\
\cmidrule{3-13}
Core & Speedup over & 4 & 8 & 9 & 16 & 17 & 25 & 33 & 41 & 128 & 4096 & 65536\\
\midrule
\input{uretilen/length.tex} 
\bottomrule
\end{tabular}
\end{table}

\subsection{New data in every call}
\label{sec:stream}
A program that writes a file converts different numbers in each call and moves forward in its output. We repeated the comparison under these conditions, with 65536 new numbers per measurement in calls of 4096. The numbers come from an array of 4.2 million, and the texts of a measurement are written one behind the other into its own part of a buffer of 168\,MB. Before each measurement the program converts 4096 other numbers without being timed. The numbers of a measurement return only after 63 other measurements. By then the inner caches no longer hold them, and the branch predictors can use only what is common to the whole data set. For every program, the text of all 64 parts was checked once without being timed.

\begin{table}[t]
\caption{Conversion of new data in every call, geometric means over the nine double-precision and the ten single-precision sets.}
\label{tab:stream}
\footnotesize
\begin{tabular}{l rr @{\hspace{12pt}} rr}
\toprule
 & \multicolumn{2}{c}{Double} & \multicolumn{2}{c}{Single}\\
\cmidrule(r{12pt}){2-3}\cmidrule{4-5}
 & P-core & E-core & P-core & E-core\\
\midrule
\input{uretilen/stream.tex} 
\bottomrule
\end{tabular}
\end{table}

Table~\ref{tab:stream} shows that the gain remains. The factors over the fastest library are \nDblStrLibP{} and \nDblStrLibE{} in double precision, against \nDblLibP{} and \nDblLibE{} for the repeated arrays, and \nFltStrLibP{} and \nFltStrLibE{} in single precision, against \nFltLibP{} and \nFltLibE. In double precision B\"uke is ahead on each of the nine sets, by at least \nStrMinP{} and \nStrMinE{} times. It is also ahead on nine of the ten single-precision sets, by at least \nStrFltNineMinP{} and \nStrFltNineMinE{} times. The exception is the set of random bit patterns, for which the factors are \nStrRbitP{} and \nStrRbitE. On the E-core the libraries are thus faster for this set. The function that writes nothing beyond the output needs on average less than 2\% more time than the main function in both precisions.

\subsection{Zeros}
\begin{figure}[t]
\centering\includegraphics{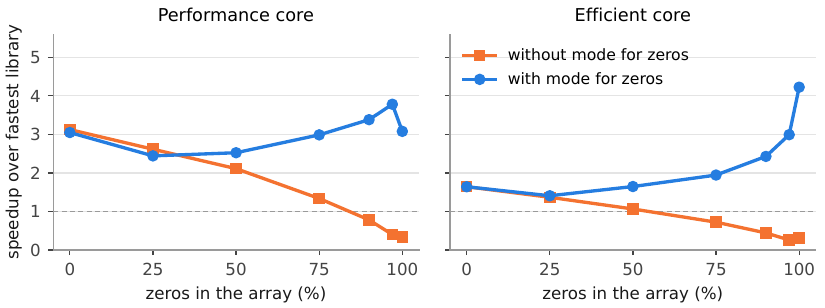}
\caption{Speedup over the fastest library for double-precision arrays of 4096 numbers with a given fraction of zeros. The other numbers are normally distributed. The dashed line marks equal speed.}
\label{fig:zeros}
\Description{Two line charts. Without the mode for zeros the speedup falls below one as zeros become dominant. With the mode it stays above 1.3 on both cores.}
\end{figure}

Figure~\ref{fig:zeros} varies the fraction of zeros in arrays of normally distributed numbers. Without the mode of Section~\ref{sec:zeros}, the libraries overtake B\"uke when most of the array is zero, and on an array of zeros they are about three times faster. With the mode, B\"uke is ahead at every point, by at least \nZdMinP{} times on the P-core and \nZdMinE{} times on the E-core. With arrays of 65536 numbers the smallest factors are \nZdLongMinP{} and \nZdLongMinE. The mode has a cost where zeros are frequent but not dominant. At 25\% zeros a few blocks cross the threshold of one third by chance, and B\"uke enters the mode without a benefit. This adds \nZdCostP\% to the time on the P-core and \nZdCostE\% on the E-core in double precision, and \nZfCostP\% and \nZfCostE\% in single precision. The smallest factors for single precision are \nZfMinP{} and \nZfMinE.

\subsection{Missing values}
\label{sec:missing}
Table~\ref{tab:missing} replaces a share of the numbers by NaN, at random positions in arrays of prices with two decimals and of normally distributed numbers. For the normally distributed numbers, the libraries need less time if many values are missing. In B\"uke a NaN costs as much as any other number, and the block needs the test for these values and the text of the exponents in addition. Its double-precision times rise by \nMissCostMin\% to \nMissCostMax\%, depending on the data, the share and the core. B\"uke nevertheless stays ahead of the libraries at every share. In double precision the smallest factors are \nMissMinP{} and \nMissMinE, for normally distributed numbers with half of the values missing. In single precision they are \nMissFltMinP{} and \nMissFltMinE.

\begin{table}[t]
\caption{Speedup over the fastest library for arrays of 4096 numbers with a given share of missing values (NaN).}
\label{tab:missing}
\footnotesize
\begin{tabular}{ll rrrrr @{\hspace{12pt}} rrrrr}
\toprule
 & & \multicolumn{5}{c}{Performance core} & \multicolumn{5}{c}{Efficient core}\\
\cmidrule(r{12pt}){3-7}\cmidrule{8-12}
Other numbers & Precision & 0\% & 1\% & 5\% & 20\% & 50\% & 0\% & 1\% & 5\% & 20\% & 50\%\\
\midrule
\input{uretilen/missing.tex} 
\bottomrule
\end{tabular}
\end{table}

\subsection{Real data}
\label{sec:real}
Table~\ref{tab:real} repeats the comparison for sixteen arrays of real data. Fourteen come from the example data of the Python packages matplotlib, scikit-learn and statsmodels, one is an output array of a numerical simulation, and one is a log of simulated memory latencies. Each array holds the first 16384 numbers of its source, or all of them if there are fewer, rounded down to a multiple of four. Tables with several columns were read row by row, including any numbers in their header lines. Cells without a number were skipped. The mean factors are \nRealLibP{} on the P-core and \nRealLibE{} on the E-core, close to those for the synthetic data. Most of these arrays contain short decimals, and fff is the fastest library on \nRealFffFirstP{} of the sixteen on the P-core and on \nRealFffFirstE{} on the E-core. With median times the mean factors are \nRealMedP{} and \nRealMedE, and against the fastest of all programs, tuned baselines included, \nRealAllP{} and \nRealAllE. B\"uke is faster than all three libraries on every array. The smallest factors are \nRealMinP{} on the P-core and \nRealMinE{} on the E-core. Both belong to the stock prices, most of which go through the exact level (Section~\ref{sec:ties}).

\begin{table}[t]
\caption{Time per number in nanoseconds for sixteen real arrays. Columns as in Table~\ref{tab:double}. The arrays hold between 2492 and 16384 numbers.}
\label{tab:real}
\scriptsize\setlength{\tabcolsep}{2.4pt}
\begin{tabular}{l rrrrrrrr @{\hspace{6pt}} rrrrrrrr}
\toprule
 & \multicolumn{8}{c}{Performance core} & \multicolumn{8}{c}{Efficient core}\\
\cmidrule(r{6pt}){2-9}\cmidrule{10-17}
 & & & & tuned & \code{to\_} & & \multicolumn{2}{c@{\hspace{6pt}}}{speedup} & & & & tuned & \code{to\_} & & \multicolumn{2}{c}{speedup}\\
Array & \.Zmij & xjb & fff & base & \code{chars} & B\"uke & min & med & \.Zmij & xjb & fff & base & \code{chars} & B\"uke & min & med\\
\midrule
\input{uretilen/real.tex} 
\bottomrule
\end{tabular}
\end{table}

\subsection{Single precision}
Table~\ref{tab:single} gives the results for single precision. The mean factors are \nFltLibP{} and \nFltLibE, with median times \nFltMedP{} and \nFltMedE. The library fff is the fastest of the three on six of the ten sets. The smallest factors, \nFltMinP{} and \nFltMinE, belong to the prices. Against the fastest of all programs for each data set the factors are \nFltAllP{} and \nFltAllE. Random bit patterns take B\"uke longest. Their exponents are spread over the whole range, and most numbers are printed in scientific notation. B\"uke is \nRbitLibP{} times as fast as the libraries on the P-core and \nRbitLibE{} times as fast on the E-core. The time on this set depends on how well the processor predicts the branches. With median times the factors are \nRbitMedP{} and \nRbitMedE, and for arrays of 65536 numbers, which are too long to be learned, they fall to \nRbitLongLibP{} and \nRbitLongLibE. The mean factors at this length are \nFltLongLibP{} and \nFltLongLibE.

\begin{table}[t]
\caption{Time per number in nanoseconds for arrays of 4096 single-precision numbers. Columns as in Table~\ref{tab:double}.}
\label{tab:single}
\scriptsize\setlength{\tabcolsep}{2.5pt}
\begin{tabular}{l rrrrrrrr @{\hspace{6pt}} rrrrrrrr}
\toprule
 & \multicolumn{8}{c}{Performance core} & \multicolumn{8}{c}{Efficient core}\\
\cmidrule(r{6pt}){2-9}\cmidrule{10-17}
 & & & & tuned & \code{to\_} & & \multicolumn{2}{c@{\hspace{6pt}}}{speedup} & & & & tuned & \code{to\_} & & \multicolumn{2}{c}{speedup}\\
Data set & \.Zmij & xjb & fff & base & \code{chars} & B\"uke & min & med & \.Zmij & xjb & fff & base & \code{chars} & B\"uke & min & med\\
\midrule
\input{uretilen/single.tex} 
\bottomrule
\end{tabular}
\end{table}

\subsection{Other processors}
\label{sec:cpus}
We repeated the measurements on four server processors: an AMD EPYC 9B45 (Zen~5), an AMD EPYC 9B14 (Zen~4), an Intel Xeon Platinum 8581C (Emerald Rapids), and an Intel Xeon of the Haswell generation, the first from Intel with AVX2. We rented them as virtual machines of Google Cloud, which does not disclose the model number of the last one. Each machine had two or four logical processors and ran only this experiment, under Ubuntu 24.04 with GCC 13.3 and Clang 18.1. The programs, the data and the method are the same as before. All programs, including B\"uke, were compiled on the machine itself with \code{-march=native} where the desktop processor had its own name. Except on the Haswell processor, the builds of xjb with this option contain its AVX-512 code.

\begin{table}[t]
\caption{Results on six core types. The first two columns repeat the values of the desktop processor (P-core and E-core). The other columns are server processors. The synthetic arrays have 4096 numbers unless a row says otherwise, and the real arrays 2492 to 16384. A dash marks a processor without 52-bit vector products.}
\label{tab:cpus}
\footnotesize
\begin{tabular}{l rr @{\hspace{12pt}} rrrr}
\toprule
 & \multicolumn{2}{c}{Desktop} & \multicolumn{4}{c}{Server}\\
\cmidrule(r{12pt}){2-3}\cmidrule{4-7}
 & P-core & E-core & Zen 5 & Zen 4 & Emerald R. & Haswell\\
\midrule
\input{uretilen/cpus.tex} 
\bottomrule
\end{tabular}
\end{table}

B\"uke is ahead of the libraries on all six core types, by a margin that depends on the processor. Over the nine double-precision sets, it is \nSrvLo{} to \nSrvHi{} times as fast as the fastest library on the servers. If every call converts new data, as in Section~\ref{sec:stream}, the factors are \nSrvStrLo{} to \nSrvStrHi. For single precision they are \nSrvFltLo{} to \nSrvFltHi. On the real data the mean factor lies between \nSrvRealLo{} and \nSrvRealHi, and B\"uke is the fastest on each of the sixteen arrays. Its smallest factor for a single array lies between \nSrvRealMinLo{} and \nSrvRealMinHi. On the four sets of single-precision numbers with ties (Section~\ref{sec:ties}) the factors are \nSrvTieLo{} to \nSrvTieHi. Against the fastest of all programs for each double-precision set, tuned baselines included, they are \nSrvAllLo{} to \nSrvAllHi. As on the desktop processor, fff is the fastest library for the sets with short numbers and for the sevenths. For the other five sets it is a build of xjb, on the three processors with AVX-512 one that contains its AVX-512 code. B\"uke itself is written for AVX2 and uses 256-bit vectors on all of them.

The weak points are the same as well. Arrays of subnormal numbers are slower than in the libraries on every processor, and large integers and integers with many ties are slower on all processors except the P-core. For 65536 random single-precision bit patterns the factors are \nRbitLongZenV{} on Zen~5, \nRbitLongZenIV{} on Zen~4, \nRbitLongEmr{} on Emerald Rapids and \nRbitLongHsw{} on Haswell. If every call converts new numbers of this kind, the libraries draw level on Zen~5 and Emerald Rapids, with factors of 0.97 and 1.02. At 4 and 9 numbers the libraries are on average faster everywhere, and at 8 numbers the outcome depends on the processor. At 17 numbers Emerald Rapids gives a factor of 1.00. Apart from that, B\"uke is on average ahead on the servers at every length that we measured from 16 numbers on. The last rows repeat the experiment on the decision, averaged over the same four data sets as before. On every processor the first level with two doubles is the fastest of the variants and the scalar decision the slowest, on the E-core about level with the exact level for every number.

The speed of a virtual machine also depends on what else runs on its host. An earlier series of measurements, with the preceding version of the package on other machines of the same four types, gave mean factors of 2.14 on Zen~5, 2.51 on Zen~4, 2.18 on Emerald Rapids and 2.05 on Haswell for the nine double-precision sets, against \nDblLibZenV, \nDblLibZenIV, \nDblLibEmr{} and \nDblLibHsw{} in Table~\ref{tab:cpus}. On the two AMD processors the times of B\"uke and of the fastest library agree to within about 1\%. On Emerald Rapids every program took between 11 and 25\% longer this time. On Haswell the libraries took the same time as before, B\"uke took 10\% less, and the baseline that tests four numbers at a time took 3 to 7\% less although its code had not changed.

On the Haswell processor there is also a delay when 256-bit instructions follow a long stretch of scalar code. We measured it with calls of 1024 numbers after two milliseconds of scalar work (program \code{warmup.cpp} of the package). The first call took \nWarmFirst\,ns per number and the fourth \nWarmFourth\,ns. From the seventh call on, the time stayed within 0.1\,ns of \nWarmLast\,ns. The total delay is about \nWarmUs\,\textmu s, and a scalar pause of 100\,\textmu s hardly brings any of it back. On this processor, a program that writes a single short array now and then will therefore see a smaller gain, or none.

A program that must run on many processors cannot be compiled for one of them. We therefore also measured B\"uke compiled for any processor with AVX2 (\code{-march=x86-64-v3}). Compared with the native build, its time for the nine sets is \nVthreeCostZenV\% longer on Zen~5, \nVthreeCostZenIV\% longer on Zen~4, \nVthreeCostEmr\% longer on Emerald Rapids, and \nVthreeCostHsw\% shorter on Haswell. For shorter arrays the difference is at most 12\%.

\section{Related Work}
\label{sec:related}
\textbf{Shortest output of one number.} Steele and White~\cite{steele1990dragon} defined the problem and solved it with long integers, and Burger and Dybvig~\cite{burger1996free} made the method faster. Grisu~\cite{loitsch2010grisu} used 64-bit integers and detected the rare inputs for which they are not enough, which it passed to a slower algorithm. Our first level follows the same principle, but its fallback, the exact level, also runs in vector lanes and settles ties and near ties alike. Ry\=u~\cite{adams2018ryu} removed the fallback with 128-bit products and was later extended to a fixed number of digits~\cite{adams2019printf}. Schubfach~\cite{giulietti2020schubfach} reduced the search for the shortest decimal to a few candidates on two adjacent grids, and Dragonbox~\cite{jeon2022dragonbox}, the yy algorithm of the yyjson library~\cite{guo2026yyjson}, \.Zmij~\cite{zverovich2026zmij} and xjb~\cite{xiang2026xjb} refined this idea. The recent library fff~\cite{gen7402026} first tries a coarse decimal grid. For magnitudes between $2^{-7}$ and $2^{52}$ it needs only one product of two 64-bit integers for this, and from 8 on it derives the digit on the next finer grid from the same product. Grisu-Exact~\cite{jeon2020grisuexact} and Tej\'u Jagu\'a~\cite{neri2025teju} also find the shortest decimal of one number. Cox~\cite{cox2026} derives printing and parsing from a single scaling operation that usually needs one wide product. Champagne Gareau and Lemire~\cite{champagne2026review} compare many of these algorithms experimentally.

\textbf{Floating-point arithmetic in the conversion.} Gay~\cite{gay1990} produces a small fixed number of digits with floating-point operations and an error bound, and turns to long integers if the bound does not settle the result. Ziv~\cite{ziv1991} rounds elementary functions with the same kind of test and increases the precision until it succeeds. Errol~\cite{andrysco2016errol} is the closest to this work in its arithmetic. It represents the ends of the rounding interval as pairs of doubles, proves an error bound, and generates the digits one after the other until the two ends differ. The inputs for which the bound is not sufficient are found in advance and stored in a table. B\"uke uses pairs of doubles for a single test and obtains all digits from the resulting integer. It needs no digit loop and no table of exceptions, and the same operations run in every vector lane. Algorithms for sums of two and three doubles are known as double-word~\cite{joldes2017} and triple-word arithmetic~\cite{fabiano2019}. We need only a few such operations on operands of a known size, and bound their errors for each exponent instead of using the general bounds.

\textbf{Hard cases.} Paxson~\cite{paxson1991} searched for the numbers that are hardest to convert between binary and decimal in order to test conversion programs. Our search in Section~\ref{sec:correctness} has the same aim for the two decisions, and counts over all significands of an exponent at once.\par

\textbf{Vector instructions within a number.} \.Zmij and xjb produce the digits of one significand with vector instructions, and fff inserts the decimal point with a byte shuffle. Champagne Gareau and Lemire~\cite{champagne2026int} do the same for integers with AVX-512 and choose a variant according to the digit counts found in a sample of the array. In all of these, a vector holds parts of a single number.

\textbf{Parallelism across numbers.} Graphics processors convert numbers in parallel by nature. A library by NVIDIA runs Ry\=u on them, with one thread per number of a column~\cite{nvidia2023cast}. Each thread there executes the scalar algorithm, for which the hardware provides wide integer products. For integers, the Sneller database converts several numbers together in AVX-512 lanes~\cite{kobalicek2023}. For floating-point numbers on processors, Champagne Gareau and Lemire~\cite{champagne2026review} and Xiang and Wang~\cite{xiang2026xjb} propose vectorized batch conversion as future work. Khilnaney~\cite{khilnaney2026} interleaves the scalar conversions of four numbers. This gave no consistent gain on an Intel processor and 4 to 8\% on an Apple processor, and the report leaves conversion in vector lanes open because AVX2 and NEON lack the wide products. To our knowledge, the algorithm in this paper is the first to decide the shortest decimal of several numbers together in the vector lanes of a processor.

\section{Conclusion}
Converting an array of floating-point numbers to text can use vector instructions across the numbers, and not only within each of them. The step that is hardest to express in vector lanes, the choice of the shortest decimal, needs no wide integer product. Two doubles and an error bound settle it for most data, and three doubles settle the remaining cases, except for some powers of two that are left to scalar code. In all tests, B\"uke produced the same bytes as the GNU implementation of \code{std::to\_chars}. It runs \nDblLibP{} times as fast as the fastest current library on a performance core and \nDblLibE{} times as fast on an efficient core, averaged over nine data sets of 4096 numbers. With median times the factors are \nDblMedP{} and \nDblMedE. Against the fastest of all programs for each data set, including our own tuned baselines, the factors are \nDblAllP{} and \nDblAllE. If each call converts new data, the factors over the fastest library are \nDblStrLibP{} and \nDblStrLibE. On four server processors they lie between \nSrvLo{} and \nSrvHi{} for repeated arrays and between \nSrvStrLo{} and \nSrvStrHi{} for new data. Arrays of fewer than about two dozen numbers gain less or nothing. Data that consists only of subnormal numbers is written more slowly than by the libraries. The same holds for integers above $2^{53}$ on most of the processors. On the efficient core it also holds for long arrays of random single-precision bit patterns, and there is no gain there for single-precision data stored as doubles if nearly every number needs the exact level.

The method uses only fused multiply-add, integer arithmetic on small lanes and byte shuffles. These operations also exist in AVX-512, NEON and SVE. The error bounds assume only operations that round to nearest, not a vector width, so they would also hold for versions with these instruction sets, which remain to be written.

\begin{acks}
The author used Claude (Anthropic) to draft and revise the text and to write the software and scripts. The author is responsible for the content.
\end{acks}

\bibliographystyle{ACM-Reference-Format}
\bibliography{references}

\end{document}

%% file: uretilen/macros.tex
\newcommand{\nAblExactE}{1.46}
\newcommand{\nAblExactP}{1.32}
\newcommand{\nAblIfmaE}{1.04}
\newcommand{\nAblIfmaMin}{1}
\newcommand{\nAblIfmaP}{1.01}
\newcommand{\nAblIntE}{1.16}
\newcommand{\nAblIntMax}{20}
\newcommand{\nAblIntP}{1.13}
\newcommand{\nAblScalarE}{1.48}
\newcommand{\nAblScalarP}{1.63}
\newcommand{\nAblShortMax}{36}
\newcommand{\nAblShortMin}{8}
\newcommand{\nBigIntLibE}{0.78}
\newcommand{\nBigIntLibP}{1.11}

\newcommand{\nDblAllE}{1.61}

\newcommand{\nDblAllP}{2.30}

\newcommand{\nDblExaE}{1.77}

\newcommand{\nDblExaP}{2.51}

\newcommand{\nDblLibE}{1.65}
\newcommand{\nDblLibEmr}{2.07}
\newcommand{\nDblLibHsw}{2.28}

\newcommand{\nDblLibP}{2.74}
\newcommand{\nDblLibZenIV}{2.50}
\newcommand{\nDblLibZenV}{2.13}

\newcommand{\nDblMedE}{1.68}

\newcommand{\nDblMedP}{2.53}

\newcommand{\nDblNsE}{4.35}

\newcommand{\nDblNsP}{2.20}

\newcommand{\nDblOldE}{1.83}
\newcommand{\nDblOldP}{3.34}

\newcommand{\nDblOtherLibE}{1.48}

\newcommand{\nDblOtherLibP}{2.59}

\newcommand{\nDblSeedLibE}{1.64}

\newcommand{\nDblSeedLibP}{2.73}

\newcommand{\nDblShortLibE}{2.03}

\newcommand{\nDblShortLibP}{3.07}

\newcommand{\nDblStdE}{7.4}

\newcommand{\nDblStdP}{11.9}

\newcommand{\nDblStrLibE}{1.62}

\newcommand{\nDblStrLibP}{2.46}

\newcommand{\nDblTwentyfiveLibE}{1.08}

\newcommand{\nFltAllE}{1.53}

\newcommand{\nFltAllP}{2.13}

\newcommand{\nFltLibE}{1.59}

\newcommand{\nFltLibP}{2.25}

\newcommand{\nFltLongLibE}{1.71}

\newcommand{\nFltLongLibP}{2.29}

\newcommand{\nFltMedE}{1.60}

\newcommand{\nFltMedP}{2.02}

\newcommand{\nFltMinE}{1.34}
\newcommand{\nFltMinP}{1.71}

\newcommand{\nFltStrLibE}{1.65}

\newcommand{\nFltStrLibP}{2.19}

\newcommand{\nMissCostMax}{30}
\newcommand{\nMissCostMin}{4}

\newcommand{\nMissFltMinE}{1.22}
\newcommand{\nMissFltMinP}{1.65}

\newcommand{\nMissMinE}{1.05}
\newcommand{\nMissMinP}{1.69}

\newcommand{\nRbitLibE}{1.44}
\newcommand{\nRbitLibP}{1.96}

\newcommand{\nRbitLongEmr}{1.06}
\newcommand{\nRbitLongHsw}{1.17}
\newcommand{\nRbitLongLibE}{0.84}
\newcommand{\nRbitLongLibP}{1.11}
\newcommand{\nRbitLongZenIV}{1.22}
\newcommand{\nRbitLongZenV}{1.02}
\newcommand{\nRbitMedE}{1.10}
\newcommand{\nRbitMedP}{1.37}
\newcommand{\nRealAllE}{1.72}

\newcommand{\nRealAllP}{2.37}

\newcommand{\nRealFffFirstE}{13}
\newcommand{\nRealFffFirstP}{14}

\newcommand{\nRealLibE}{1.76}

\newcommand{\nRealLibP}{2.63}

\newcommand{\nRealMedE}{1.76}

\newcommand{\nRealMedP}{2.47}

\newcommand{\nRealMinE}{1.12}

\newcommand{\nRealMinP}{1.74}

\newcommand{\nRepHiE}{1.65}

\newcommand{\nRepHiP}{2.75}

\newcommand{\nRepLoE}{1.63}

\newcommand{\nRepLoP}{2.71}

\newcommand{\nShareBits}{4.0}
\newcommand{\nShareBitsSub}{3.3}
\newcommand{\nShareStocks}{87}
\newcommand{\nShareWide}{3.4}

\newcommand{\nSixAllLo}{1.61}
\newcommand{\nSixHi}{2.74}
\newcommand{\nSixLo}{1.65}
\newcommand{\nSixStrHi}{2.51}
\newcommand{\nSixStrLo}{1.62}
\newcommand{\nSrvAllHi}{2.28}
\newcommand{\nSrvAllLo}{1.89}
\newcommand{\nSrvFltHi}{2.20}
\newcommand{\nSrvFltLo}{1.99}
\newcommand{\nSrvHi}{2.50}
\newcommand{\nSrvLo}{2.07}

\newcommand{\nSrvRealHi}{2.58}
\newcommand{\nSrvRealLo}{2.19}
\newcommand{\nSrvRealMinHi}{1.54}
\newcommand{\nSrvRealMinLo}{1.40}

\newcommand{\nSrvStrHi}{2.51}
\newcommand{\nSrvStrLo}{2.02}
\newcommand{\nSrvTieHi}{2.60}
\newcommand{\nSrvTieLo}{1.30}

\newcommand{\nStrFltNineMinE}{1.33}
\newcommand{\nStrFltNineMinP}{1.67}

\newcommand{\nStrMinE}{1.30}
\newcommand{\nStrMinP}{2.00}
\newcommand{\nStrRbitE}{0.82}
\newcommand{\nStrRbitP}{1.08}

\newcommand{\nSubnLibE}{0.62}
\newcommand{\nSubnLibP}{0.96}

\newcommand{\nTestCount}{2\,000\,003\,072}
\newcommand{\nTestSeq}{40\,000\,000}
\newcommand{\nTestSeqNumbers}{7\,739\,808\,526}
\newcommand{\nVthreeCostEmr}{4}
\newcommand{\nVthreeCostHsw}{1}
\newcommand{\nVthreeCostZenIV}{9}
\newcommand{\nVthreeCostZenV}{5}
\newcommand{\nWarmFirst}{25.7}
\newcommand{\nWarmFourth}{9.8}
\newcommand{\nWarmLast}{8.4}
\newcommand{\nWarmUs}{27}
\newcommand{\nZdCostE}{3}
\newcommand{\nZdCostP}{8}
\newcommand{\nZdLongMinE}{1.62}
\newcommand{\nZdLongMinP}{1.87}

\newcommand{\nZdMinE}{1.41}
\newcommand{\nZdMinP}{2.44}

\newcommand{\nZfCostE}{4}
\newcommand{\nZfCostP}{11}

\newcommand{\nZfMinE}{1.78}

\newcommand{\nZfMinP}{2.61}

%% file: uretilen/double.tex
price & 7.30 & 7.26 & 4.57 & 3.69 & 40.9 & 1.49 & 3.06 & 2.72 & 8.38 & 8.08 & 6.18 & 6.50 & 46.7 & 3.08 & 2.01 & 2.06 \\
coordinate & 7.40 & 7.32 & 4.63 & 3.75 & 37.5 & 1.51 & 3.06 & 2.69 & 8.37 & 7.88 & 6.32 & 6.44 & 44.6 & 3.08 & 2.05 & 2.11 \\
integer & 7.35 & 7.34 & 4.59 & 3.11 & 10.1 & 1.49 & 3.07 & 2.72 & 8.36 & 8.06 & 6.25 & 5.25 & 13.7 & 3.08 & 2.03 & 2.09 \\
sum & 7.43 & 7.50 & 7.78 & 6.06 & 28.1 & 2.39 & 3.11 & 2.93 & 8.35 & 7.87 & 10.24 & 8.41 & 34.2 & 4.85 & 1.62 & 1.67 \\
sevenths & 7.45 & 7.51 & 5.06 & 6.06 & 26.0 & 2.41 & 2.10 & 2.01 & 8.40 & 8.18 & 6.52 & 7.73 & 31.7 & 4.87 & 1.34 & 1.37 \\
widened single & 7.50 & 7.58 & 9.80 & 6.11 & 29.3 & 2.50 & 3.01 & 2.84 & 8.38 & 8.09 & 11.92 & 7.77 & 37.4 & 4.97 & 1.63 & 1.63 \\
exponential & 8.03 & 7.60 & 8.49 & 6.37 & 25.1 & 2.77 & 2.75 & 2.58 & 8.83 & 7.97 & 10.58 & 9.58 & 31.7 & 5.16 & 1.55 & 1.57 \\
random bits & 7.90 & 7.70 & 8.26 & 6.94 & 28.4 & 3.24 & 2.38 & 2.24 & 8.92 & 8.34 & 12.58 & 10.99 & 35.6 & 5.92 & 1.41 & 1.39 \\
mixed & 6.89 & 6.68 & 7.37 & 6.11 & 24.3 & 2.81 & 2.37 & 2.23 & 7.80 & 7.45 & 9.56 & 8.79 & 28.8 & 5.40 & 1.38 & 1.40 \\
\midrule
geometric mean & 7.47 & 7.38 & 6.45 & 5.16 & 26.2 & 2.20 & 2.74 & 2.53 & 8.42 & 7.99 & 8.56 & 7.77 & 32.3 & 4.35 & 1.65 & 1.68 \\
\midrule
dyadic & 7.34 & 7.36 & 4.70 & 6.01 & 43.6 & 1.86 & 2.53 & 2.30 & 8.42 & 8.19 & 6.50 & 8.03 & 51.6 & 3.66 & 1.78 & 1.78 \\
large integer & 7.74 & 7.61 & 10.63 & 7.59 & 36.1 & 6.86 & 1.11 & 1.04 & 8.52 & 7.92 & 15.57 & 8.92 & 51.9 & 10.22 & 0.78 & 0.78 \\
subnormal & 7.62 & 7.82 & 8.70 & 24.48 & 23.0 & 7.91 & 0.96 & 0.88 & 8.51 & 8.47 & 12.66 & 29.50 & 28.5 & 13.77 & 0.62 & 0.61 \\

%% file: uretilen/ties.tex
uniform on $[0,1)$ & 1.9\% & 7.40 & 2.46 & 3.01 & 2.84 & 8.10 & 4.98 & 1.63 & 1.62 \\
log-uniform, $10^{-4}$ to $10^{4}$ & 50.3\% & 7.48 & 2.92 & 2.56 & 2.37 & 8.21 & 6.17 & 1.33 & 1.31 \\
normal, $\sigma=100$ & 94.5\% & 5.24 & 3.24 & 1.62 & 1.63 & 7.37 & 7.12 & 1.04 & 1.06 \\
uniform on $[0,1000)$ & 99.5\% & 5.13 & 3.26 & 1.57 & 1.59 & 7.00 & 7.23 & 0.97 & 1.00 \\
integers, $10^{16}$ to $10^{18}$ & 98.1\% & 7.49 & 7.33 & 1.02 & 0.96 & 7.88 & 11.92 & 0.66 & 0.67 \\

%% file: uretilen/stages.tex
integer & 40 & 2.0 & 2.2 & 2.2 & 2.6 & 9.0 & 4.3 & 3.9 & 3.7 & 2.5 & 14.5 \\
price & 40 & 2.0 & 2.2 & 2.2 & 2.2 & 8.7 & 4.3 & 3.9 & 3.7 & 2.5 & 14.5 \\
sum & 58 & 3.4 & 3.4 & 2.6 & 4.1 & 13.5 & 7.5 & 5.3 & 4.3 & 4.3 & 21.4 \\
exponential & 67 & 3.4 & 3.4 & 2.6 & 5.3 & 14.8 & 7.5 & 5.3 & 4.3 & 5.6 & 22.7 \\
random bits & 85 & 5.2 & 3.8 & 2.9 & 6.4 & 18.3 & 10.6 & 6.0 & 4.7 & 6.7 & 28.0 \\

%% file: uretilen/length.tex
P-core & libraries & 0.68 & 1.10 & 0.91 & 1.58 & 1.36 & 1.71 & 1.60 & 1.78 & 2.43 & 2.74 & 2.73 \\
P-core & all programs & 0.67 & 1.05 & 0.88 & 1.42 & 1.30 & 1.60 & 1.48 & 1.66 & 2.08 & 2.30 & 2.34 \\
E-core & libraries & 0.69 & 0.98 & 0.74 & 1.28 & 0.91 & 1.08 & 1.08 & 1.20 & 1.52 & 1.65 & 1.78 \\
E-core & all programs & 0.69 & 0.96 & 0.74 & 1.24 & 0.91 & 1.08 & 1.08 & 1.20 & 1.50 & 1.61 & 1.71 \\

%% file: uretilen/stream.tex
fastest library (ns) & 6.26 & 7.49 & 4.53 & 5.76 \\
B\"uke (ns) & 2.54 & 4.62 & 2.07 & 3.49 \\
\midrule
speedup over the fastest library & 2.46 & 1.62 & 2.19 & 1.65 \\
the same, median times & 2.21 & 1.63 & 1.98 & 1.64 \\
over the fastest of all programs & 2.19 & 1.59 & 2.07 & 1.55 \\
over programs with the same bytes & 2.40 & 1.82 & 2.11 & 1.62 \\

%% file: uretilen/missing.tex
price & double & 3.07 & 2.77 & 2.58 & 2.37 & 2.47 & 2.01 & 1.97 & 1.86 & 1.74 & 1.58 \\
normal & double & 3.10 & 2.80 & 2.65 & 2.28 & 1.69 & 1.62 & 1.60 & 1.50 & 1.33 & 1.05 \\
price & single & 1.71 & 1.65 & 1.66 & 1.80 & 1.94 & 1.34 & 1.28 & 1.24 & 1.22 & 1.27 \\
normal & single & 3.32 & 3.16 & 2.86 & 2.48 & 1.90 & 2.13 & 1.99 & 1.79 & 1.53 & 1.34 \\

%% file: uretilen/real.tex
topobathy & 7.41 & 7.84 & 4.61 & 3.12 & 10.3 & 1.48 & 3.11 & 2.85 & 8.81 & 9.13 & 6.35 & 5.25 & 13.5 & 3.07 & 2.07 & 2.06 \\
latency log & 7.35 & 7.70 & 4.61 & 3.39 & 9.4 & 1.48 & 3.12 & 2.96 & 8.48 & 8.63 & 6.39 & 5.72 & 12.9 & 3.05 & 2.09 & 2.09 \\
fault elevation & 7.30 & 7.39 & 4.61 & 3.63 & 8.5 & 1.47 & 3.13 & 3.04 & 8.36 & 8.12 & 6.26 & 5.75 & 12.2 & 3.05 & 2.05 & 2.08 \\
CO$_2$ & 7.38 & 7.30 & 4.62 & 5.06 & 19.5 & 1.51 & 3.06 & 2.70 & 8.36 & 7.89 & 6.12 & 7.41 & 25.0 & 3.08 & 1.99 & 2.04 \\
wine & 7.18 & 7.31 & 4.55 & 3.96 & 30.1 & 1.54 & 2.96 & 2.62 & 8.22 & 8.17 & 6.16 & 6.80 & 36.0 & 3.19 & 1.93 & 1.93 \\
breast cancer & 7.31 & 7.36 & 4.75 & 5.81 & 33.8 & 1.62 & 2.94 & 2.89 & 8.33 & 8.16 & 6.56 & 7.97 & 40.3 & 3.26 & 2.02 & 2.01 \\
fair & 7.47 & 8.33 & 4.63 & 5.44 & 13.2 & 1.76 & 2.63 & 2.44 & 9.74 & 10.71 & 6.38 & 7.72 & 17.0 & 3.54 & 1.80 & 1.80 \\
fair (PT) & 6.55 & 7.82 & 4.27 & 3.77 & 9.2 & 1.61 & 2.66 & 2.45 & 8.11 & 9.38 & 5.78 & 5.90 & 12.2 & 3.29 & 1.76 & 1.77 \\
simulation field & 7.59 & 7.48 & 7.26 & 6.32 & 28.7 & 2.20 & 3.30 & 3.10 & 8.53 & 8.11 & 9.73 & 8.54 & 34.3 & 3.89 & 2.09 & 2.08 \\
star98 & 7.09 & 7.08 & 4.51 & 6.09 & 29.4 & 1.99 & 2.27 & 2.20 & 7.90 & 7.77 & 6.35 & 7.72 & 35.2 & 3.88 & 1.64 & 1.65 \\
fertility & 7.33 & 7.38 & 5.42 & 6.00 & 32.2 & 2.39 & 2.27 & 2.20 & 8.37 & 8.10 & 7.63 & 8.60 & 39.3 & 4.87 & 1.57 & 1.57 \\
diabetes & 7.47 & 7.46 & 9.57 & 6.13 & 29.3 & 2.46 & 3.04 & 2.87 & 8.38 & 7.89 & 12.77 & 8.58 & 35.6 & 4.89 & 1.61 & 1.66 \\
digits, standardized & 7.28 & 7.29 & 9.81 & 6.10 & 26.2 & 2.62 & 2.78 & 2.69 & 8.02 & 7.84 & 13.35 & 8.28 & 33.2 & 5.05 & 1.55 & 1.55 \\
digits & 4.98 & 5.64 & 3.29 & 3.65 & 7.8 & 1.72 & 1.92 & 1.73 & 6.68 & 7.49 & 4.48 & 5.75 & 9.8 & 2.63 & 1.71 & 1.59 \\
randhie & 4.11 & 4.79 & 2.88 & 3.85 & 12.1 & 1.47 & 1.96 & 1.74 & 5.05 & 5.70 & 3.85 & 5.19 & 15.1 & 2.48 & 1.55 & 1.52 \\
stocks & 7.51 & 7.71 & 5.67 & 6.08 & 30.4 & 3.25 & 1.74 & 1.74 & 8.38 & 8.18 & 7.87 & 8.26 & 38.5 & 7.00 & 1.12 & 1.14 \\
\midrule
geometric mean & 6.87 & 7.19 & 5.04 & 4.75 & 18.0 & 1.85 & 2.63 & 2.47 & 8.04 & 8.14 & 6.88 & 6.97 & 22.7 & 3.62 & 1.76 & 1.76 \\

%% file: uretilen/single.tex
price & 5.52 & 6.13 & 2.77 & 4.17 & 22.3 & 1.62 & 1.71 & 1.57 & 7.30 & 6.34 & 3.98 & 4.67 & 27.6 & 2.97 & 1.34 & 1.36 \\
coordinate & 5.50 & 6.11 & 3.42 & 4.21 & 21.7 & 1.64 & 2.09 & 1.93 & 7.29 & 6.32 & 4.72 & 5.07 & 26.4 & 2.95 & 1.60 & 1.64 \\
integer & 5.50 & 6.16 & 2.79 & 4.16 & 20.7 & 1.62 & 1.72 & 1.58 & 7.28 & 6.32 & 4.18 & 4.66 & 25.3 & 2.96 & 1.41 & 1.44 \\
dyadic & 5.49 & 6.18 & 3.87 & 4.18 & 29.9 & 1.68 & 2.30 & 2.18 & 7.33 & 6.40 & 4.65 & 5.07 & 34.9 & 2.99 & 1.56 & 1.77 \\
sum & 5.51 & 6.09 & 3.60 & 4.05 & 14.4 & 1.64 & 2.19 & 2.03 & 7.29 & 6.32 & 4.54 & 4.77 & 19.0 & 2.96 & 1.53 & 1.57 \\
sevenths & 5.50 & 6.22 & 3.47 & 4.19 & 18.9 & 1.66 & 2.08 & 1.98 & 7.32 & 6.38 & 4.72 & 5.16 & 22.8 & 2.96 & 1.60 & 1.65 \\
widened single & 5.56 & 6.21 & 5.68 & 4.21 & 21.6 & 1.67 & 3.33 & 2.99 & 7.29 & 6.32 & 6.88 & 5.12 & 26.2 & 2.97 & 2.13 & 2.13 \\
exponential & 5.58 & 6.11 & 6.29 & 4.62 & 18.7 & 1.86 & 2.99 & 2.76 & 7.36 & 6.32 & 8.47 & 5.34 & 21.8 & 3.42 & 1.85 & 1.85 \\
mixed & 4.89 & 5.39 & 5.11 & 4.61 & 21.6 & 1.88 & 2.60 & 2.42 & 6.43 & 5.59 & 6.86 & 5.32 & 23.8 & 3.45 & 1.62 & 1.69 \\
random bits & 5.70 & 6.22 & 6.17 & 6.42 & 25.5 & 2.91 & 1.96 & 1.37 & 7.35 & 6.36 & 8.21 & 7.73 & 28.3 & 4.41 & 1.44 & 1.10 \\
\midrule
geometric mean & 5.47 & 6.08 & 4.13 & 4.44 & 21.2 & 1.79 & 2.25 & 2.02 & 7.22 & 6.26 & 5.51 & 5.24 & 25.3 & 3.18 & 1.59 & 1.60 \\

%% file: uretilen/cpus.tex
\multicolumn{7}{l}{\emph{Time per number (ns), nine double-precision sets}}\\
fastest library & 6.04 & 7.17 & 6.36 & 9.55 & 8.45 & 17.04 \\
B\"uke & 2.20 & 4.35 & 2.99 & 3.82 & 4.08 & 7.46 \\
\midrule
\multicolumn{7}{l}{\emph{Speedup over the fastest library}}\\
nine double-precision sets & 2.74 & 1.65 & 2.13 & 2.50 & 2.07 & 2.28 \\
real data (16 arrays) & 2.63 & 1.76 & 2.28 & 2.58 & 2.19 & 2.34 \\
ten single-precision sets & 2.25 & 1.59 & 2.14 & 2.20 & 1.99 & 2.10 \\
price & 3.06 & 2.01 & 2.75 & 3.07 & 2.67 & 2.78 \\
random bits & 2.38 & 1.41 & 1.67 & 2.03 & 1.61 & 1.80 \\
large integer & 1.11 & 0.78 & 0.82 & 0.90 & 0.73 & 0.89 \\
subnormal & 0.96 & 0.62 & 0.74 & 0.85 & 0.71 & 0.80 \\
integers with ties & 1.02 & 0.66 & 0.74 & 0.81 & 0.68 & 0.77 \\
nine double-precision sets, new data in every call & 2.46 & 1.62 & 2.18 & 2.51 & 2.02 & 2.18 \\
ten single-precision sets, new data in every call & 2.19 & 1.65 & 2.40 & 2.37 & 2.16 & 2.09 \\
zeros, least favourable share & 2.44 & 1.41 & 1.72 & 2.00 & 1.59 & 1.97 \\
missing values, least favourable case & 1.69 & 1.05 & 1.25 & 1.35 & 1.28 & 1.47 \\
\midrule
\multicolumn{7}{l}{\emph{Speedup over the fastest library, nine double-precision sets, other lengths}}\\
4 numbers & 0.68 & 0.69 & 0.73 & 0.80 & 0.66 & 0.77 \\
8 numbers & 1.10 & 0.98 & 0.89 & 1.06 & 0.87 & 1.17 \\
9 numbers & 0.91 & 0.74 & 0.78 & 0.90 & 0.67 & 0.97 \\
16 numbers & 1.58 & 1.28 & 1.36 & 1.55 & 1.35 & 1.57 \\
128 numbers & 2.43 & 1.52 & 1.94 & 2.29 & 1.89 & 2.06 \\
65536 numbers & 2.73 & 1.78 & 2.22 & 2.56 & 2.13 & 2.30 \\
\midrule
\multicolumn{7}{l}{\emph{Speedup over the fastest of all programs}}\\
nine double-precision sets & 2.30 & 1.61 & 2.06 & 2.28 & 1.89 & 2.05 \\
real data (16 arrays) & 2.37 & 1.72 & 2.19 & 2.41 & 2.02 & 2.11 \\
ten single-precision sets & 2.13 & 1.53 & 1.97 & 2.04 & 1.95 & 2.04 \\
\midrule
\multicolumn{7}{l}{\emph{Speedup over the fastest library, median times}}\\
nine double-precision sets & 2.53 & 1.68 & 2.14 & 2.49 & 2.08 & 2.26 \\
real data (16 arrays) & 2.47 & 1.76 & 2.29 & 2.58 & 2.20 & 2.34 \\
ten single-precision sets & 2.02 & 1.60 & 2.16 & 2.28 & 2.03 & 2.10 \\
\midrule
\multicolumn{7}{l}{\emph{Time with another decision, relative to two doubles}}\\
scalar integer product & 1.63 & 1.48 & 1.68 & 1.79 & 1.50 & 1.56 \\
vector product, 32-bit pieces & 1.13 & 1.16 & 1.20 & 1.17 & 1.18 & 1.05 \\
vector product, 52-bit pieces & 1.01 & 1.04 & 1.05 & 1.04 & 1.05 & -- \\
exact level for every number & 1.32 & 1.46 & 1.33 & 1.44 & 1.32 & 1.43 \\